\documentclass[a4paper,11pt]{article}
\usepackage[T1]{fontenc}
\usepackage[utf8]{inputenc}
\usepackage[american]{babel}
\usepackage[a4paper,left=26.15mm,right=26.15mm,top=26.5mm,bottom=26.5mm,includefoot,footskip=7.5mm]{geometry}
\usepackage{newtxtext}
\usepackage{amsmath,amssymb,booktabs,graphicx,caption,float,xcolor,titlesec}
\usepackage{newtxmath,siunitx,microtype,etoolbox,placeins,tabularx,ragged2e,needspace}
\usepackage{flafter}
\definecolor{ink}{HTML}{172F40}
\definecolor{sea}{HTML}{006862}
\definecolor{rust}{HTML}{B0522F}
\usepackage[numbers,sort&compress]{natbib}
\usepackage{xurl}
\usepackage[unicode,bookmarksnumbered=true,colorlinks=true,linkcolor=sea,citecolor=sea,urlcolor=sea]{hyperref}
\usepackage{bookmark}
\newcommand{\PaperTitleFirst}{Lithium-ion battery measurements shape learning,}
\newcommand{\PaperTitleSecond}{and learning shapes their predictive value}
\newcommand{\PaperTitle}{\PaperTitleFirst\space\PaperTitleSecond}
\newcommand{\PaperAuthor}{Yuyang Wu and Aiping Jiang}
\newcommand{\AuthorLine}{\PaperAuthor\textsuperscript{*}}
\newcommand{\PaperEmail}{ap724@shu.edu.cn}
\newcommand{\PaperAffiliation}{Shanghai University}
\title{\PaperTitle}
\author{\AuthorLine\\\PaperAffiliation}
\date{}
\hypersetup{pdftitle={\PaperTitle},pdfauthor={\PaperAuthor},
 pdfsubject={Measurement design and machine learning for battery impedance prediction},
 pdfstartpage=1,pdfstartview=Fit}
\DeclareCaptionFont{chart}{\fontsize{10}{12}\selectfont}
\DeclareCaptionFont{caplabel}{\color{ink}\bfseries}
\titleformat{\section}{\sffamily\bfseries\color{ink}\fontsize{14}{17}\selectfont}{\thesection}{.7em}{}
\titleformat{\subsection}{\sffamily\bfseries\color{ink}\fontsize{11.8}{14.5}\selectfont\raggedright}{\thesubsection}{.65em}{}
\titlespacing*{\section}{0pt}{12pt plus 2pt minus 2pt}{5pt}
\titlespacing*{\subsection}{0pt}{9pt plus 2pt minus 2pt}{4pt}
\newcommand{\E}{\mathbb E}
\newcommand{\sq}{\mathrm{m}\Omega^{2}}
\newcommand{\mo}{\mathrm{m}\Omega}
\newcommand{\s}{\,\mathrm{s}}
\newcommand{\ms}{\,\mathrm{ms}}
\newcommand{\hz}{\,\mathrm{Hz}}
\newcommand{\ip}[2]{\langle #1,#2\rangle}
\newcommand{\norm}[1]{\lVert #1\rVert}
\newcommand{\caplead}[1]{{\bfseries\color{ink}#1}}
\newcommand{\sublead}[1]{\par\addvspace{5pt}\noindent{\bfseries\color{ink}#1}\enspace\ignorespaces}
\newcommand{\introquestion}[2]{\par\addvspace{3pt}\noindent\hangindent=1.65em\hangafter=1\makebox[1.65em][l]{\color{sea}\sffamily\bfseries #1.}#2\par}
\AtBeginEnvironment{thebibliography}{\interlinepenalty=10000}
\begin{document}
\fontsize{10.5}{13.6}\selectfont
\setlength{\abovedisplayskip}{6pt plus 1pt minus 2pt}
\setlength{\belowdisplayskip}{6pt plus 1pt minus 2pt}
\setlength{\abovedisplayshortskip}{3pt}
\setlength{\belowdisplayshortskip}{5pt}
\begingroup
\centering\setlength{\parskip}{0pt}
{\color{ink}\bfseries\fontsize{14}{20}\selectfont
\PaperTitleFirst\\
\PaperTitleSecond\par}
\vspace{11pt}
{\fontsize{12.2}{15}\selectfont\AuthorLine\par}
\vspace{3pt}
{\fontsize{10.5}{13.5}\selectfont\itshape\PaperAffiliation\par}
\vspace{2pt}
{\fontsize{10}{12}\selectfont\textsuperscript{*}Corresponding author\enspace \href{mailto:\PaperEmail}{\PaperEmail}\par}
\endgroup
\vspace{11pt}
\pdfbookmark[1]{Abstract}{abstract}
\noindent{\color{ink}\sffamily\bfseries Abstract}\par\nobreak
\noindent Testing lithium-ion batteries is costly and time-consuming, often leaving researchers with too few independent samples to train machine learning models. With limited training data, researchers can improve prediction accuracy by refining the learning algorithm or by designing experiments that yield more useful information. Yet more information does not always lead to more accurate predictions. Using battery impedance prediction as a case study, we show that physical measurements determine both how much information is available and how difficult it is for a model to use that information. In turn, the predictive value of a measurement depends on the size of the training set and how the model uses the information. We derive and empirically validate a mathematical criterion that predicts when two measurements switch from complements to substitutes or vice versa. Experimental design can therefore change the number of training samples needed to reach a given accuracy. This criterion helps researchers decide which signals to measure directly and which can be inferred reliably from other measurements.
\par
\section{Introduction}\label{sec:introduction}

Measuring the capacity of a lithium-ion cell requires a controlled charge--discharge test. Establishing its cycle life can take months or even years~\cite{luh}. Running these tests on many cells ties up equipment for extended periods at considerable cost~\cite{attiaClosedLoop2020}. To accelerate battery assessment, researchers have trained machine learning models to estimate capacity from voltage relaxation after charging and to predict cycle life from discharge curves recorded early in cycling~\cite{tongjidata,severson}. Training these models still requires measured capacities or lifetimes for many cells. A single cell can yield many discharge curves but only one observed cycle life. The cost of testing thus limits the number of independent samples available for training.

Researchers have pursued two main approaches to improving prediction accuracy when few training cells are available. The first is to improve how models use existing data. Incorporating knowledge of battery degradation into neural network training, for example, has enabled accurate state-of-health estimation with relatively few training cells~\cite{wang}. Other studies have used unlabeled data to improve state-of-health estimates and cycle life predictions~\cite{linUnlabeledSOH2023,guoFewShot2024}. A small amount of data from a new operating regime can also help adapt existing models to predict more accurately under those conditions~\cite{luMetaSOH2024,nowackiFT}. The second approach is to design more informative experiments~\cite{kiefer1959optimum}. In electrochemical parameter identification, researchers have designed current waveforms based on the sensitivity of terminal voltage to individual parameters, improving the precision of parameter estimates~\cite{parkOED,pozziOED}. For prediction tasks, measurements can be chosen sequentially to maximize the expected reduction in predictive uncertainty given the observations already available~\cite{mackay1992information,covert}.\unskip\hfil\break
Yet more information does not always lead to more accurate predictions. When estimating battery capacity from impedance spectra, Gasper et al.~\cite{gasper2022} found that a linear model performed best with the full spectrum, whereas Gaussian process regression and random forests each achieved their highest accuracy with just two frequencies. To understand why, we need to distinguish how much information a measurement provides from how much of it the model can use. Even if an additional variable explains more of the variation in the target, the error incurred in estimating its effect from a finite sample can offset the benefit~\cite{breimanFreedman}. The relationships a model must learn depend in turn on which physical processes the experiment measures directly. Could a change in what we measure make these relationships easier to learn and thereby reduce the number of training cells needed for a given accuracy?

\newpage
This question points to a fundamental choice in battery testing. Which physical responses warrant direct measurement, and which can a model reliably infer from other signals? Direct measurement consumes experimental resources, whereas inference requires enough training data to establish how the responses are related. We examine this trade-off by predicting lithium-ion cell impedance from the voltage response to a current pulse. To shorten impedance tests, researchers have optimized excitation waveforms~\cite{binary,sundaresan} and predicted impedance spectra from voltage responses to short current pulses~\cite{tang,tian}. Both the sampling interval and the duration of the signal affect reconstruction accuracy~\cite{ko}. Pulse voltages and impedance spectra probe the same polarization processes in the time and frequency domains, respectively. The relative sensitivity of voltage to fast and slow polarization varies over the course of a pulse~\cite{schmidt,wild}. A model given only late voltage changes may therefore have to infer the contribution of fast polarization to impedance from its association with slow polarization. An early voltage reading could reduce this dependence and make the prediction task easier to learn. In turn, the value of that reading may depend on how reliably the model can learn the association from existing data. We address three questions.
\introquestion{1}{Under what conditions does the information gained from a physical measurement improve a model's predictions?}
\introquestion{2}{Can a measurement make learning easier, so that two readings with overlapping information complement each other in prediction and reduce the number of training cells needed for a given accuracy?}
\introquestion{3}{How do training set size and the way a model uses information change the value of a measurement? Can a single condition explain reversals in both directions between complementarity and substitution?}

We combine battery dynamics with statistical learning theory to characterize how physical measurements and machine learning influence each other. For linear prediction, we prove that the gain from an additional measurement equals its information value minus the additional cost of learning to use it. Our analysis of six public datasets shows that measurement choices can themselves change the difficulty of learning. An early voltage reading can leave less new information for the late reading to supply. It can also reduce the model's reliance on the association between fast and slow polarization, limiting overcorrection when the late reading arrives. When the latter effect dominates, the readings substitute for each other as sources of information yet complement each other in prediction. Increasing the training set size or changing how the model uses the readings can shift the balance between these effects. We derive the critical condition at which the effects cancel. It explains both directions of reversal and allows us to predict when a reversal will occur and when it is impossible. This result provides a basis for tailoring experiments to the available data and the model. By prioritizing physical responses that the model cannot reliably infer, researchers can reach a target accuracy with fewer training cells or shorter measurements.

\section{Methods}\label{sec:methods}

\subsection{Isolating the contribution of each reading}\label{sec:mdata}

\begin{figure}[H]
\centering\includegraphics[width=.925\linewidth]{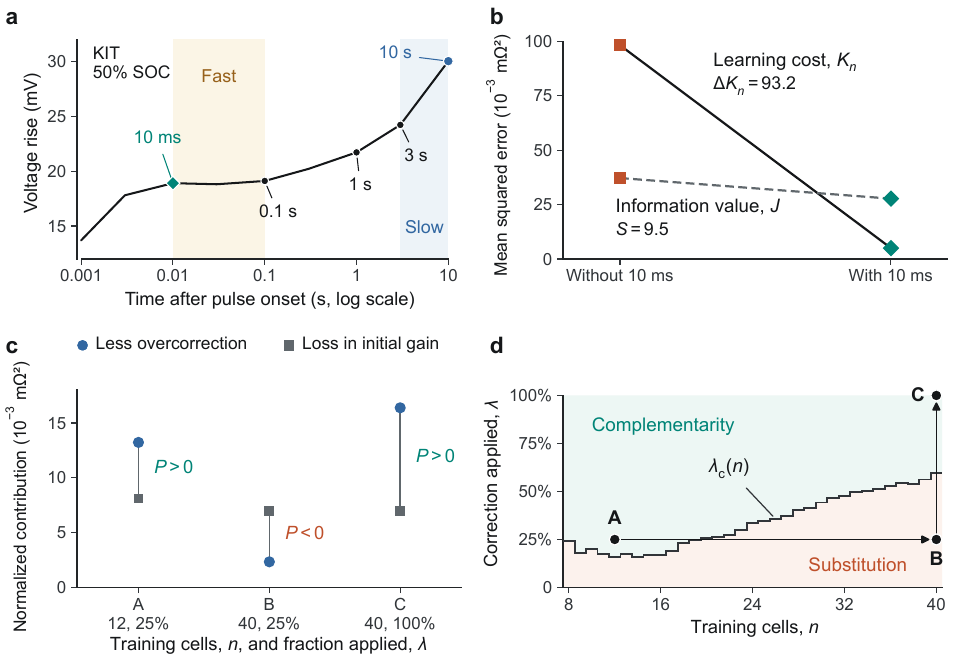}\par
\caption{\caplead{When two readings of the pulse response complement or substitute for each other.} (a) Measured voltage and sampling times for KIT cells. (b) Information value and additional learning cost of the late reading with and without the early reading. Estimates use the full historical dataset and least-squares models trained on \(12\) cells. (c) Gain from reducing overcorrection versus loss from weakening the initial effect of the correction, evaluated using Eq.~\eqref{eq:runified} on historical conditions excluded from training. (d) Critical curve along which these effects balance. From A to B, the training set grows. From B to C, the model applies a larger fraction of the correction.}
\label{fig:overview}
\end{figure}

An early voltage reading may improve the final prediction simply by supplying additional information. To determine whether it also helps the model use the late reading, we compare the gain from extending the test with and without the early reading. This comparison also underlies tests for feature interactions~\cite{ioerger1999detecting}. We extract four sets of readings from each voltage trace (Table~\ref{tab:mpaired}) and fit a separate model to each set~\cite{lei2018distribution}. For each pair of sampling schemes, we calculate the reduction in prediction error when we extend the test from \(3\s\) to \(10\s\). The difference between these reductions measures how the early reading affects the value of the late one (Fig.~\ref{fig:overview}).

\begin{table}[H]
\caption{Four sampling schemes for KIT charging pulses. Times are in seconds after current onset.}\label{tab:mpaired}
\centering
{\fontsize{10.5}{13.4}\selectfont\renewcommand{\arraystretch}{1.1}
\begin{tabular*}{\linewidth}{@{\extracolsep{\fill}}lccc@{}}
\toprule
Early reading & Short test (\(3\s\)) & Long test (\(10\s\)) & Gain from the late reading \\
\midrule
Omitted & \(0.1,\ 1,\ 3\) & \(0.1,\ 1,\ 3,\ 10\) & \(G_{0,n}\)\\
At \(10\ms\) & \(0.01,\ 0.1,\ 1,\ 3\) & \(0.01,\ 0.1,\ 1,\ 3,\ 10\) & \(G_{1,n}\)\\
\bottomrule
\end{tabular*}}
\end{table}

Our main experiments use cell aging data from the Karlsruhe Institute of Technology (KIT)~\cite{luh,kit}. We pair each charging pulse with the impedance spectrum recorded at the same state of charge during the same checkup. We use voltage differences between consecutive readings to predict the negative imaginary part of the impedance, \(-\operatorname{Im}Z\), at each frequency. All four schemes use identical training and held-out sets. We average squared errors over frequencies and checkups within each cell and then weight cells equally so that cells with more checkups do not dominate the analysis.

We adapt the sampling schemes to the protocols of five other public datasets~\cite{tang,panasonic,calb,p42a,albatross}. We test whether historical data predict the direction of the interaction by fitting models separately for each dataset. The six datasets comprise \(396\) cells. All records from a cell stay together in each split (Supplementary Material~\ref{sec:sdata}).

\subsection{Estimating information value and learning cost}\label{sec:mvalue}

To separate information value from learning cost, we compare two fits to the same historical data. First, we fit the best linear predictors for the short and long tests using all historical cells. We define the information value \(J\) as the drop in minimum mean squared error. It measures how much additional variation in impedance the late reading explains.

\needspace{80pt}We then repeatedly draw \(n\) historical cells and fit least-squares models with an intercept using the same inputs. For each scheme, the mean excess error relative to the corresponding minimum measures the cost of learning from a finite sample. This difference is the excess mean squared error in random-design regression~\cite{hsuOLS}. We denote the learning cost for the long test minus that for the short test by \(K_n\). Both estimates use all historical cells as the reference, including those drawn for training. We use these estimates to predict whether an early reading increases or decreases the gain from the late reading. We test this prediction by comparing the two error reductions on held-out cells (Supplementary Material~\ref{sec:sestimate}).

\subsection{Sampling time and the stability of the correction}\label{sec:mphysics}

The early reading in Table~\ref{tab:mpaired} increases the number of observations by one. To isolate the effect of timing, we hold both test duration and the number of readings fixed in the constant-current segment following current reversal in KIT. Using \(50\) historical conditions, we identify the pair of schemes that differ most in their ability to resolve fast polarization among those with similar information values for the late reading. Only the first sampling time differs, at \(10\ms\) or \(30\ms\) after current reversal. On the remaining \(26\) conditions, we check whether the information values remain similar and compare how the models revise their predictions when the test extends from \(10\s\) to \(60\s\).

When the model relies on the slow response to infer the contribution of fast polarization, chance associations in the training sample may distort the magnitude of the correction. We repeatedly resample the training cells while holding the test records fixed to assess whether earlier sampling reduces the variability of the correction. We then keep all readings unchanged and fix one component of the regression coefficient for the late voltage at its historical estimate, namely the projection onto the spectral signature of fast polarization. If this narrows the gap between schemes, estimation error in that component helps explain the advantage of sampling earlier (Supplementary Material~\ref{sec:sphysics}).

\subsection{Varying training set size and the fraction of the correction applied}\label{sec:mreverse}

Let \(f\) denote the prediction from the short test and \(d\) the prediction from the long test minus \(f\). Applying a fraction \(\lambda\) of this correction gives \(f+\lambda d\). With and without the early reading (Table~\ref{tab:mpaired}), we first hold \(\lambda\) at \(25\%\) and increase the training set from \(8\) to \(40\) cells, refitting after each addition. We then fix the predictions of the models trained on \(40\) cells and increase \(\lambda\) to \(100\%\). The first test examines how adding training cells changes the correction. The second asks whether changing only the fraction applied can reverse the interaction.

In each split, we hold out one cell from each of the \(76\) KIT aging conditions. We train on one historical cell from each of \(n\) conditions. For the remaining conditions, we use the historical cells to estimate the point at which the interaction changes sign and test that estimate on the held-out cells. Using the same records, we compare least-squares regression, ridge regression~\cite{ridge}, kernel ridge regression, a feedforward neural network, XGBoost~\cite{xgb}, and Gaussian process regression~\cite{gpml}. We ask whether historical data identify which models will exhibit a reversal when only the fraction applied changes (Supplementary Material~\ref{sec:sboundary} and~\ref{sec:smodels}).

\subsection{Measurement time and training data required for a target accuracy}\label{sec:mmodels}

We assess separately when extending the test reduces error and what resources are needed to reach a target accuracy. The first criterion is a positive gain under full correction. The second is a held-out root mean squared error of at most \(0.50\,\mo\). At a fixed training set size, we test whether measurements lasting \(3\s\) or \(10\s\) meet this target. With four readings in \(1\s\), we compare the numbers of training cells required before and after moving one reading. Because learning curves need not decrease monotonically~\cite{viering}, we report the smallest training set size at which each criterion holds and continues to hold at all larger sizes tested up to \(40\) cells.

\clearpage
\fontsize{10}{12.35}\selectfont
\section{Results}\label{sec:results}
\subsection{A late reading can add less information yet yield a larger gain in accuracy}\label{sec:result-value}

When we trained least-squares models on sets of \(12\) KIT cells, extending the test had opposite effects depending on whether we included the early reading. Without it, extending the test from \(3\s\) to \(10\s\) increased the mean squared error on held-out cells by \(0.0586\,\sq\). With the \(10\ms\) reading, the prediction was already more accurate at \(3\s\), and extending the test reduced the error by a further \(0.0257\,\sq\). Why did the same late reading become more useful once the early reading had already explained some of the variation in impedance?

For inputs \(X\) from the short test, let \(R^*(X)\) be the mean squared error of the best linear predictor in the population. Let \(R_n(X)\) be the expected mean squared error on a new cell when the linear model is fitted to \(n\) cells. Their difference, \(\mathcal E_n(X)=R_n(X)-R^*(X)\), measures the cost of estimating the relationship from a finite sample. The gain from adding the late voltage increment \(W\) is
\begin{equation}
 G_n=R_n(X)-R_n(X,W)
 =\underbrace{R^*(X)-R^*(X,W)}_{\text{information value }J}
 -\underbrace{\big[\mathcal E_n(X,W)-\mathcal E_n(X)\big]}_{\text{additional learning cost }K_n}.
 \label{eq:rgain}
\end{equation}
The best linear predictor can always ignore \(W\), so \(J\geq 0\). A fitted model, however, must estimate the effect of \(W\) from a finite set of training cells. The late reading reduces prediction error if and only if \(J>K_n\).

Subscripts \(0\) and \(1\) denote schemes without and with the early reading, respectively. Suppose that adding the early reading reduces the variation explained by the late reading by \(S=J_0-J_1\) and lowers the additional learning cost by \(\Delta K_n=K_{0,n}-K_{1,n}\). The change in the gain from the late reading is then
\begin{equation}
 P_n=G_{1,n}-G_{0,n}=\Delta K_n-S .
 \label{eq:rinter}
\end{equation}
If \(P_n>0\), the early reading increases the gain from the late reading, and the readings are complements. If \(P_n<0\), the gain decreases, and the readings are substitutes. Thus, when \(\Delta K_n>S>0\), the readings substitute for each other as sources of information yet complement each other in prediction. This is what we observed in KIT. The estimated reduction in learning cost was about ten times the value of the shared information (Fig.~\ref{fig:overview}b). The predicted increase in gain was \(0.0837\,\sq\), compared with \(0.0843\,\sq\) on held-out cells.

\begin{table}[H]
\caption{\caplead{Historical estimates correctly predict the sign of the interaction in all six datasets.} Models were trained on \(8\) cells. Values are percentages of the held-out mean squared error for the short test without the early reading in each dataset. The plot compares estimated and observed interactions. Table~\ref{tab:sraw} gives the unscaled values.}\label{tab:rsources}
\centering
\begin{minipage}[c]{.568\linewidth}
\fontsize{10.5}{13.4}\selectfont\setlength{\tabcolsep}{1.3pt}\renewcommand{\arraystretch}{1.19}
\begin{tabular*}{\linewidth}{@{\extracolsep{\fill}}l S[table-format=-1.2] S[table-format=-2.1] S[table-format=-2.1] S[table-format=-3.1] S[table-format=-3.1]@{}}
\toprule
 &\multicolumn{2}{c}{Historical estimate}&\multicolumn{3}{c}{Held-out cells}\\
\cmidrule(lr){2-3}\cmidrule(l){4-6}
Dataset & {\(J_1-J_0\)} & {\(\widehat P_n\)} & {\(G_{0,n}\)} & {\(G_{1,n}\)} & {\(P_n\)}\\
\midrule
KIT & -1.02 & 18.0 & -25.2 & -7.0 & 18.2 \\
BatDat & -0.11 & 2.7 & -20.6 & -17.5 & 3.1 \\
P42A & 0.31 & -9.1 & -36.1 & -70.5 & -34.4 \\
ALBATROSS & 0.39 & -23.8 & -37.3 & -71.2 & -33.9 \\
NCR18650B & -0.47 & -11.2 & -19.8 & -36.0 & -16.2 \\
CALB & -1.61 & -22.6 & -53.1 & -157.7 & -104.7 \\
\bottomrule
\end{tabular*}
\end{minipage}\hfill
\begin{minipage}[c]{.424\linewidth}
\includegraphics[width=\linewidth]{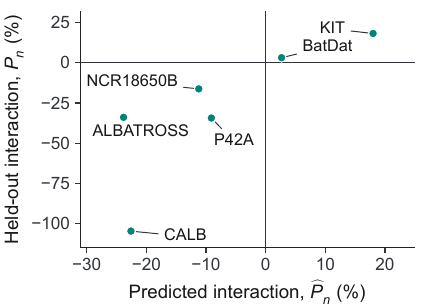}
\end{minipage}
\end{table}

The distinction is even clearer with fewer training cells. In KIT and BatDat (Table~\ref{tab:rsources}), the early reading reduced the information value of the late reading, yet the error penalty for extending the test fell. In P42A and ALBATROSS, the information value rose and the penalty grew. Using the change in information value alone would have predicted the wrong sign in all four datasets. Accounting for learning cost gave the correct sign in all six, although it underestimated the increase in the penalty for CALB.

Even when the readings are complements, extending the test can therefore worsen predictions. In this case the early reading limits the error introduced when the model uses the late voltage. To trace the source of that error, we first ask what the model must infer from the late voltage in the absence of an early reading.
\clearpage
\subsection{Why early sampling reduces the need to infer fast polarization}\label{sec:result-physics}

\begin{figure}[H]
\centering\includegraphics[width=.86\linewidth]{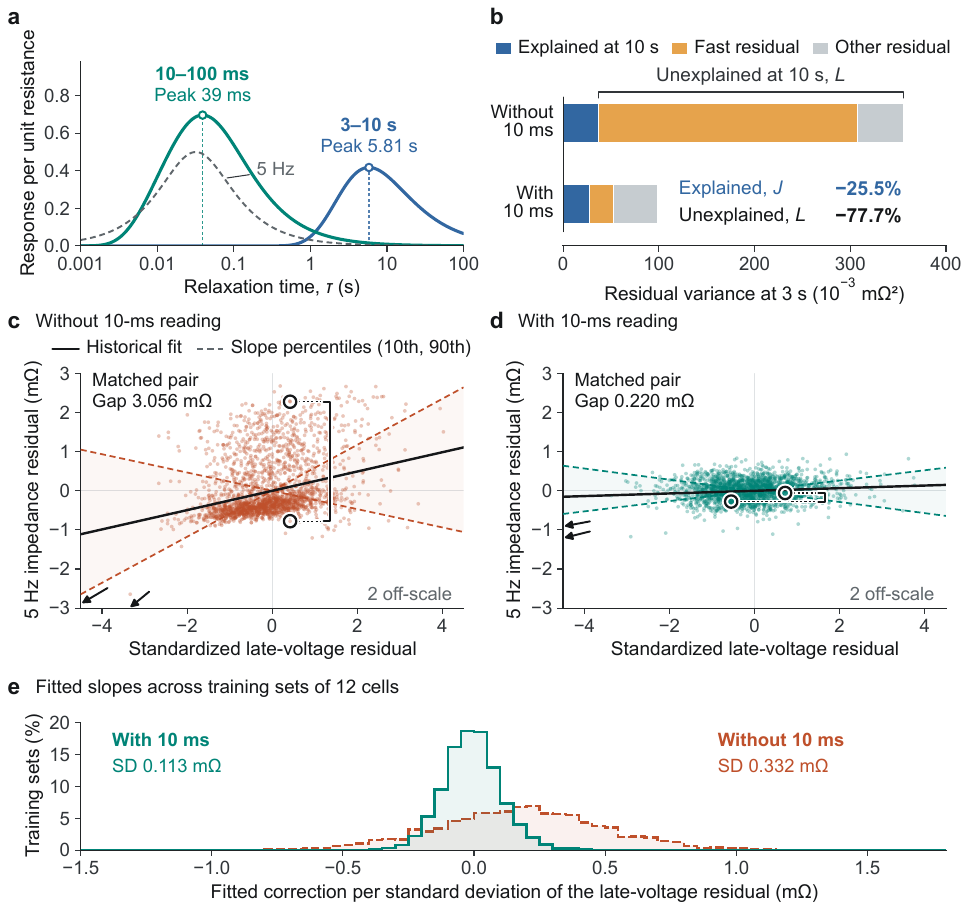}\par
\caption{\caplead{Early voltage distinguishes cells that late readings fail to resolve.} (a) Theoretical polarization contributions to voltage and impedance. (b) Residual impedance variation after the short test, averaged over three splits. Blue shows the part explained by the late voltage. Orange and gray show the remaining components parallel and orthogonal to the spectral signature of fast polarization, respectively. (c, d) Brackets show the gap in impedance residuals for the same two cells at \(50\%\) state of charge. Solid lines show historical fits and dashed lines the \(10\)th and \(90\)th percentiles of the slope. Fits include off-scale points (arrows). (e) Slope distribution for training sets of \(12\) cells.}
\label{fig:rsense}
\end{figure}

Cells with similar late voltage changes can differ markedly in high-frequency impedance. The two signals differ in their sensitivity to fast and slow polarization~\cite{schmidt,goldammerPulseDRT2021}. For a unit current step, a first-order process with relaxation time \(\tau\) contributes to the voltage increment from \(t_a\) to \(t_b\) and to the negative imaginary part of impedance at frequency \(\nu\). Per unit polarization resistance, these contributions are
\begin{equation}
 k_V(\tau)=e^{-t_a/\tau}-e^{-t_b/\tau},\qquad
 k_Z(\tau)=\frac{2\pi\nu\tau}{1+(2\pi\nu\tau)^2}.
 \label{eq:rkernel}
\end{equation}
The impedance at \(5\hz\) and the voltage increment from \(10\) to \(100\ms\) are most sensitive to processes with relaxation times of approximately \(32\ms\) and \(39\ms\), respectively. By \(3\s\), these processes have nearly reached steady state. Subsequent voltage changes mainly reflect much slower polarization processes (Fig.~\ref{fig:rsense}a).

Among pairs with identical voltage increments in all original intervals, the cells circled in Fig.~\ref{fig:rsense}c,d differed most in the early increment. Adding the \(10\ms\) reading narrowed the gap between their impedance residuals at \(5\hz\) from \(3.056\) to \(0.220\,\mo\). Why should resolving a difference missed by the original readings also help the model use the late voltage?
\clearpage

\sublead{What the late voltage explains and what remains unexplained.}
Let \(Y\) be the vector of negative imaginary parts of the impedance across frequencies, with the inner product defined as the mean of componentwise products. Regress \(Y\) and \(W\) separately on \(X\) in the population, including an intercept. Denote the impedance residual by \(\widetilde Y\) and standardize the voltage residual, assumed to have nonzero variance, to obtain \(z\). Orthogonal projection gives
\begin{equation}
 \widetilde Y=z\beta+\epsilon,\qquad
 \beta=\E(z\widetilde Y),\qquad
 \E\norm{\widetilde Y}^2=\underbrace{\norm{\beta}^2}_{J}+
 \underbrace{\E\norm{\epsilon}^2}_{L}.
 \label{eq:rspectrum}
\end{equation}
Here \(J\) is the additional variation in impedance explained by the late voltage and \(L\) is the variation left unexplained after the long test. Early sampling changes which differences in polarization the model still needs to infer, even though the late voltage retains the same sensitivity to each process. Let \(r\) collect the polarization resistances at different relaxation times. Under linear superposition, the late voltage increment is \(W=k^\top r\) and the impedance vector is \(Y=Hr\). The vector \(k\) and matrix \(H\) follow from the time- and frequency-domain responses in Eq.~\eqref{eq:rkernel}, with the current amplitude absorbed into \(k\). If \(\Sigma_X\) denotes the residual covariance after linearly predicting \(r\) from \(X\), then
\begin{equation}
 J=\frac{\norm{H\Sigma_X k}^2}{k^\top\Sigma_X k},\qquad
 J+L=\frac{1}{F}\operatorname{tr}(H\Sigma_X H^\top),
 \label{eq:rpolar}
\end{equation}
where \(F\) is the number of frequencies. Changing the early reading changes \(\Sigma_X\) while leaving \(k\) and \(H\) fixed. If the early reading primarily captures fast polarization that is weakly associated with the late voltage, \(L\) can therefore fall more sharply than \(J\).

In the historical KIT data, early sampling reduced \(J\) by \(25.5\%\) and \(L\) by \(77.7\%\) (Fig.~\ref{fig:rsense}b). The component aligned with the spectral signature of fast polarization accounted for \(99.1\%\) of the decrease in \(L\). The late voltage thus explained less variation in absolute terms but a larger share of the remaining variation, up from \(10.5\%\) to \(28.0\%\). Both changes were possible because the early reading removed mainly the variation that the late voltage explained poorly.

\sublead{Why can unexplained variation lead to overcorrection?}
In a small training set, cells with stronger slow polarization may, by chance, also exhibit stronger fast polarization. The model may then attribute impedance differences due to fast polarization to the late voltage. Another sample may yield a slope that is too low. Adding the early reading reduced the standard deviation of the slope from \(0.332\) to \(0.113\,\mo\), even though the late voltage explained a smaller fraction of the impedance variation at \(5\hz\) (Fig.~\ref{fig:rsense}e).

How does this variability affect prediction? For a prediction \(f\) from the short test and a correction \(d\) from the late reading, expanding the squared error gives
\begin{equation}
 \begin{aligned}
 R(\lambda)&=\E\norm{Y-f-\lambda d}^2,\qquad
 G(\lambda)=R(0)-R(\lambda)=2\lambda A-\lambda^2B,\\
 A&=\E\ip{Y-f}{d},\qquad B=\E\norm{d}^2,\qquad O=B-A .
 \end{aligned}
 \label{eq:rupdate}
\end{equation}
The quantity \(A\) measures how closely the correction aligns with the original prediction error. As the fraction applied increases from zero, the error initially falls at a rate of \(2A\). At full correction, the slope of the error curve is \(2O\). If \(O>0\), a slightly smaller correction would reduce error further. The model has overcorrected. Overestimates and underestimates of the regression slope can cancel on average, yet both increase the expected squared magnitude of the correction. Overcorrection can thus occur even when the slope is accurate on average.

For least squares, suppose the cells are independent and identically distributed, the design matrix has full rank, and \(\epsilon\) has conditional mean zero and constant conditional mean squared norm \(L\). The two effects then depend on \(J\) and \(L\) as follows (Supplementary Material~\ref{sec:stheory}).
\begin{equation}
 A_n=\E[w^2]\,J,\qquad O_n=\E\!\left[\frac{w^2}{Q}\right]L .
 \label{eq:rJL}
\end{equation}
Here \(Q\) is the residual sum of squares from regressing \(z\) on \(X\) in the training set, and \(w\) is the residual of that regression for a new cell. For \(J>0\), the relative mean squared error of the estimated slope for the late voltage, conditional on the training inputs, is \(L/(JQ)\). This expression reveals two ways to make learning easier. Adding training cells generally provides more variation in voltage, increasing \(Q\). Changing the sampling times can reduce \(L/J\), the unexplained variation per unit of information in the late reading. If \(\E[w^2/Q]\) is similar for two schemes, early sampling can limit overcorrection by reducing \(L\) even without increasing \(J\). This gives a testable prediction. At the same measurement budget and similar information value for the late reading, the scheme that better resolves the fast response should yield a more stable correction.
\clearpage

\sublead{Can moving just the first reading stabilize the correction?}
In the constant-current segment after current reversal in KIT, we moved the first reading from \(30\ms\) to \(10\ms\) and kept the other four times fixed. Across historical conditions, the information values of the late reading differed by only \(0.05\%\), yet earlier sampling reduced unexplained variation by \(39.0\%\). On held-out conditions, the information values differed by \(12.23\%\), exceeding the prespecified tolerance of \(10\%\). The difference in prediction error alone therefore cannot separate the effects of information value and learning difficulty.

\begin{figure}[H]
\centering\includegraphics[width=.875\linewidth]{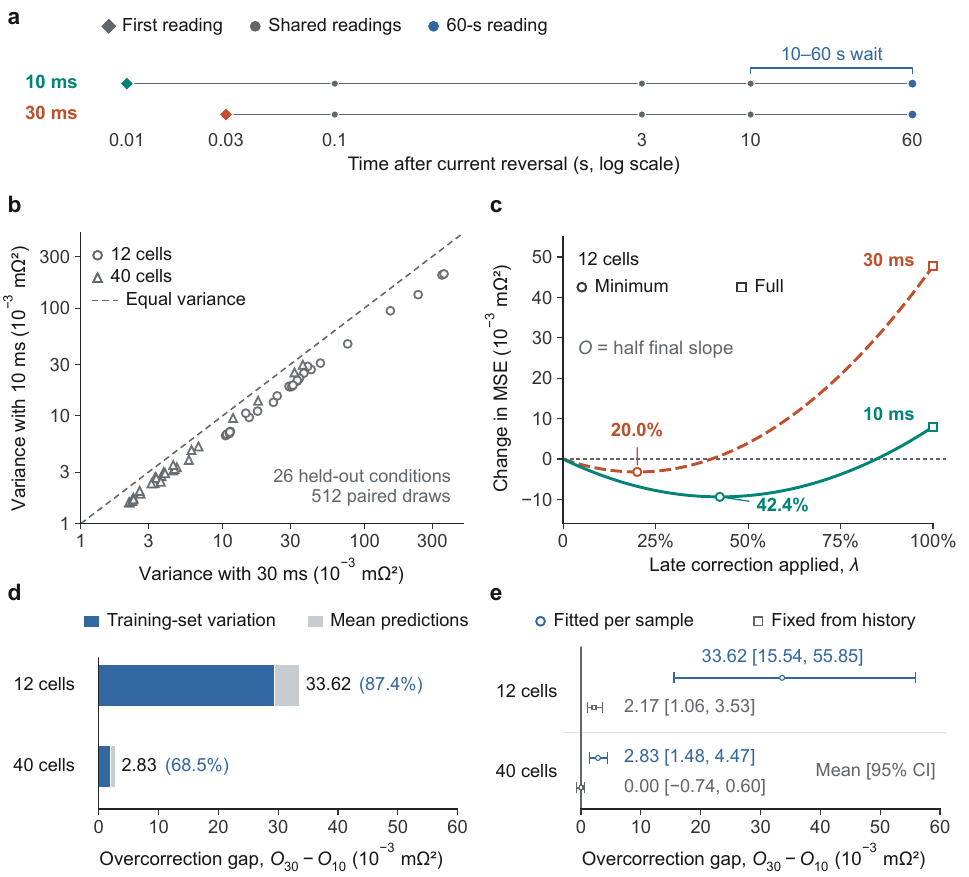}\par
\caption{\caplead{Sampling earlier and stabilizing the estimate of fast polarization both reduce overcorrection.} (a) Five readings in the first \(60\s\) after current reversal. (b) Variance of the correction across training sets. Each point represents one held-out condition. (c) Change in mean squared error relative to the short test. Circles mark minima and squares mark full correction. (d) Contributions of the mean prediction and of variability across training sets to the difference in overcorrection. Percentages in parentheses give the latter share. (e) Comparison before and after fixing the component of the late voltage coefficient aligned with fast polarization. Horizontal lines are pointwise \(95\%\) confidence intervals from paired bootstrap resampling of held-out conditions.}
\label{fig:rmechanism}
\end{figure}

We repeatedly varied the training cells while keeping each held-out record fixed. At both training set sizes, earlier sampling reduced the variance of the correction in all \(26\) held-out conditions. With \(12\) training cells, the fraction that minimized error rose from \(20.0\%\) to \(42.4\%\), although applying the full correction still increased error under both schemes. Sampling earlier allowed the model to use more of the correction, but the full correction remained too large.

At this training size, the variance of the correction and its covariance with the initial prediction accounted for \(87.4\%\) of the gap in overcorrection (Supplementary Material~\ref{sec:sfluct}). With the readings unchanged, we used the historical estimate to fix just the component of the coefficient linking late voltage to fast polarization. The gap narrowed by about nine-tenths (Fig.~\ref{fig:rmechanism}d,e). Measuring the fast response directly and stabilizing its estimate reduced the same source of error.
\clearpage
\subsection{A single condition for two types of interaction reversal}\label{sec:result-reversal}

Earlier sampling allows the model to use more of the late correction (Fig.~\ref{fig:rmechanism}). Yet if the early reading already explains some of the variation in impedance, it also leaves less room for the late correction to help. To determine which effect dominates, we compare the gains from the late reading at the same fraction of the correction applied. When the ordering of these gains changes, the readings switch between complementarity and substitution.

By Eq.~\eqref{eq:rupdate}, the gain for either scheme is \(G_n(\lambda)=\lambda(2-\lambda)A_n-\lambda^2O_n\). Subtracting the values after adding or advancing the early reading from their baseline values gives the differences in the initial effect of the correction, \(\Delta A_n=A_{0,n}-A_{1,n}\), and in overcorrection, \(\Delta O_n=O_{0,n}-O_{1,n}\). Dividing the interaction \(P_n(\lambda)=G_{1,n}(\lambda)-G_{0,n}(\lambda)\) by a common positive factor gives
\begin{equation}
 \frac{P_n(\lambda)}{\lambda(2-\lambda)}
 =\frac{\lambda}{2-\lambda}\,\Delta O_n-\Delta A_n,\qquad 0<\lambda\leq 1 .
 \label{eq:runified}
\end{equation}
For linear prediction at \(\lambda=1\), we have \(\Delta O_n-\Delta A_n=\Delta K_n-S\). Equation~\eqref{eq:rinter} explains the sign of the interaction in terms of information overlap and learning cost. Equation~\eqref{eq:runified} shows how the fraction of the correction applied changes the relative gains. The latter identity follows directly from expanding squared loss. It requires only finite second moments of the target and predictions and thus extends to nonlinear models.

\sublead{Varying the correction with the fitted models fixed.}
When the model applies only a small fraction of the correction, overcorrection has little influence. The sign of the interaction then depends mainly on which correction better offsets the short-test error. As \(\lambda\) increases, the weight \(\lambda/(2-\lambda)\) on \(\Delta O_n\) increases strictly from \(0\) to \(1\). The normalized interaction is an affine function of this weight, with endpoint values \(-\Delta A_n\) and \(\Delta O_n-\Delta A_n\). An interior reversal occurs exactly once if and only if the endpoints have strictly opposite signs. The necessary and sufficient condition and the critical fraction are
\begin{equation}
 \Delta A_n(\Delta O_n-\Delta A_n)>0,\qquad
 \lambda_c(n)=\frac{2\Delta A_n}{\Delta A_n+\Delta O_n}.
 \label{eq:rc}
\end{equation}
If \(0<\Delta A_n<\Delta O_n\), the early reading leaves less room for correction but also reduces overcorrection. Above \(\lambda_c(n)\), the second effect outweighs the first, and substitutes become complements. If \(\Delta O_n<\Delta A_n<0\), the reversal runs in the opposite direction. If \(0<\Delta O_n\leq\Delta A_n\), even full correction cannot make the readings complementary. Figure~\ref{fig:rmechanism} illustrates another case in which reversal is impossible. Earlier sampling strengthens the initial effect of the correction and reduces overcorrection, so \(\Delta A_n<0<\Delta O_n\). The readings are complements for every nonzero fraction applied.

\sublead{Increasing the training set at a fixed fraction.}
Here the weight stays fixed while \(\Delta A_n\) and \(\Delta O_n\) change. With more training cells, a model may learn the association between fast and slow polarization reliably even without the early reading. Early sampling then does less to prevent overcorrection. Once the weighted \(\Delta O_n\) falls below \(\Delta A_n\), complements become substitutes.

The large-sample limit makes this prediction precise. Suppose the predictors for the short and long tests converge in mean square to the population optima in their respective nested linear spaces. Overcorrection then tends to zero and the initial effect of the correction tends to the information value \(J\). Thus, for any fixed \(0<\lambda\leq1\),
\begin{equation}
 \lim_{n\to\infty}\frac{P_n(\lambda)}{\lambda(2-\lambda)}=-S .
 \label{eq:rasym}
\end{equation}
Under these conditions, readings that share information (\(S>0\)) yet complement each other in small samples must eventually become substitutes as the training set grows. This limit determines the eventual sign. At finite sample sizes the interaction may fluctuate and change sign more than once.

\sublead{When can the same readings reverse roles twice?}
Suppose \(0<\Delta A_n<\Delta O_n\) at two training set sizes \(n_1<n_2\). Increasing the training set may raise the critical fraction above the current fraction \(\lambda_-\), while a larger fraction \(\lambda_+\) still exceeds the new threshold. This occurs when
\begin{equation}
  \lambda_c(n_1)<\lambda_-<\lambda_c(n_2)<\lambda_+\leq 1 .
  \label{eq:rtwice}
\end{equation}
At fixed \(\lambda_-\), increasing the training set then turns complements into substitutes. Raising the fraction to \(\lambda_+\) restores complementarity without refitting the model or collecting another reading. Both reversals cross the same critical curve. Prediction errors on historical cells can thus be used to assess whether the chosen training set sizes and fractions will produce both reversals before testing new cells.
\clearpage
The critical fractions estimated from historical KIT cells satisfy Eq.~\eqref{eq:rtwice}. For least-squares regression,
\[
 \widehat\lambda_c(12)=16.1\%<25\%<\widehat\lambda_c(40)=59.7\%<100\%.
\]

\begin{figure}[H]
\centering\includegraphics[width=.935\linewidth]{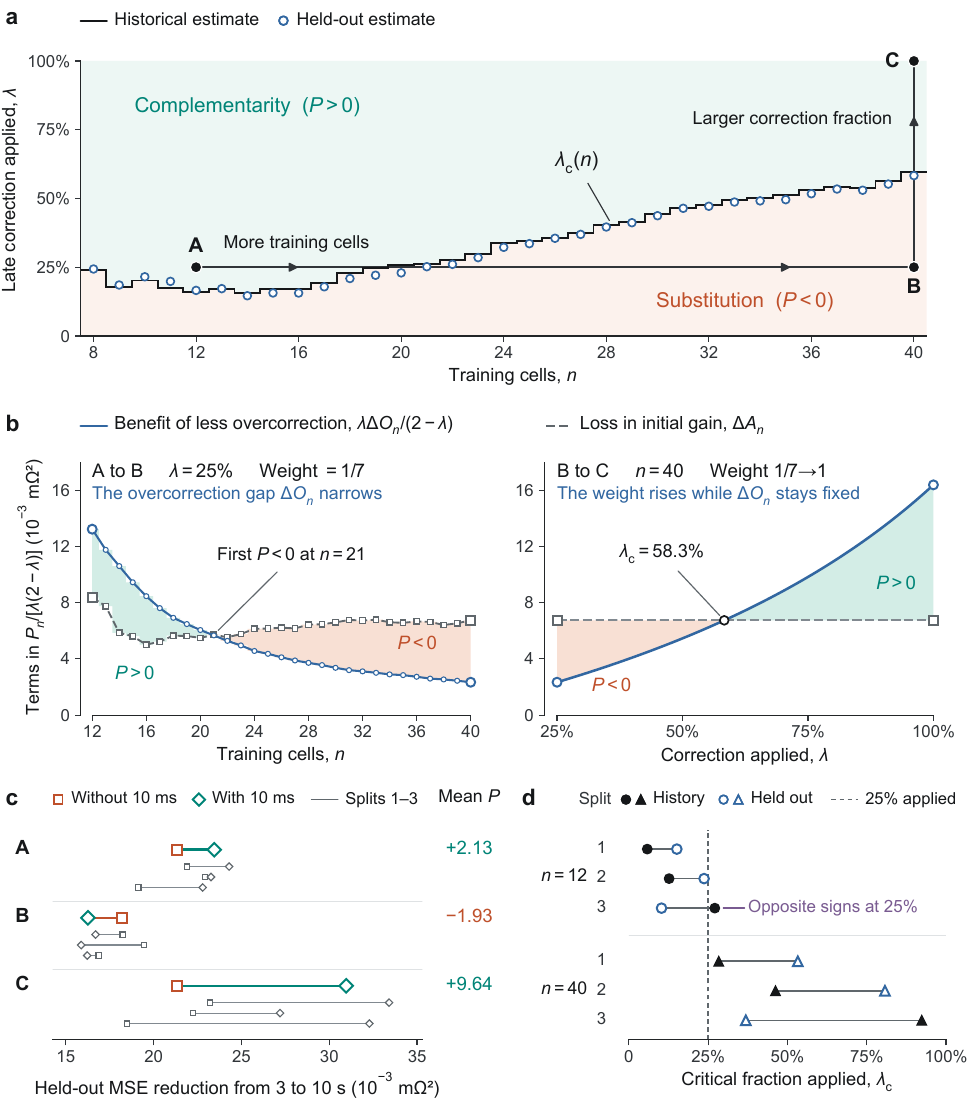}\par
\caption{\caplead{The two reversals cross the same boundary in opposite directions.} (a) Solid line, historical estimate. Open circles, held-out results. (b) On held-out cells, the blue curve minus the gray curve gives the normalized interaction in Eq.~\eqref{eq:runified}. From A to B, the training set grows at a fixed correction fraction. From B to C, the fraction increases with the fitted models held fixed. (c) Gain from extending the test from \(3\s\) to \(10\s\) under each scheme. Thick lines connect means across three splits. Thin lines show individual splits. (d) Filled and open symbols denote historical estimates and held-out results, respectively.}
\label{fig:rboundary}
\end{figure}

Both predicted reversals occurred in all three held-out splits. From A to B, the advantage of early sampling in limiting overcorrection diminished as the training set grew. From B to C, the advantage itself stayed fixed, but its weight rose from \(1/7\) to \(1\), allowing it to dominate again. The same pair of readings thus crossed the same critical curve twice.
\clearpage

At a fixed fraction of \(25\%\), the interaction first became negative at \(20\) training cells in the historical estimates and \(21\) in the held-out results. With \(40\) training cells, the predicted critical fraction was \(59.7\%\), compared with \(58.3\%\) on held-out cells. When the two effects nearly cancel, the choice of historical cells matters. In the third split, for example, the historical and held-out critical fractions fell on opposite sides of \(25\%\), giving an incorrect prediction at A (Fig.~\ref{fig:rboundary}d).

\begin{figure}[H]
\centering\includegraphics[width=.913\linewidth]{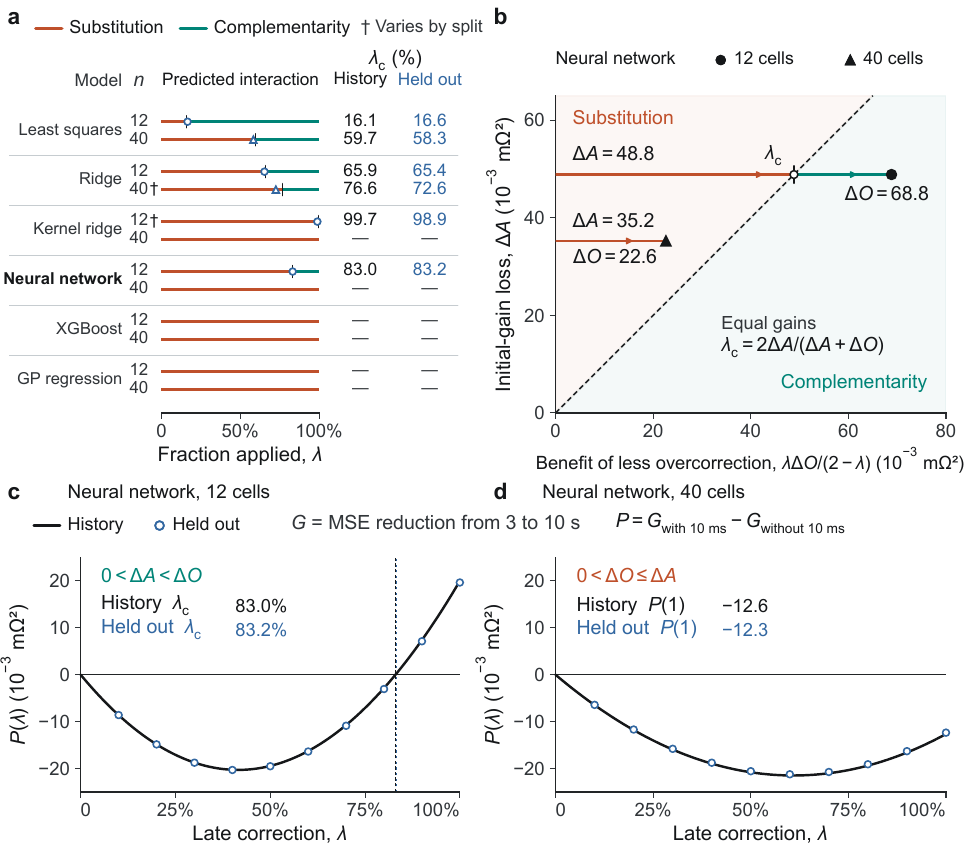}\par
\caption{\caplead{The model and training set size determine whether a reversal is possible.} (a) Short vertical lines and open symbols denote historical estimates and held-out values of the critical fraction. Horizontal bars indicate no reversal. Rust denotes substitution and teal denotes complementarity. A dagger (\(\dagger\)) flags combinations for which the split-level assessments disagree. (b) Arrows indicate increasing fractions of the neural network correction. The dashed line marks the balance between the two effects. Circles and triangles mark the endpoints for \(12\) and \(40\) training cells, respectively. (c, d) Historical predictions versus held-out results pooled across three splits.}
\label{fig:rmodels}
\end{figure}

\sublead{Can a different model also restore complementarity?}
For the same pulse readings, the answer for the neural network depended on training set size. With \(12\) training cells, the historical data predicted that the benefit of reducing overcorrection would outweigh the loss once the network applied more than \(83.0\%\) of the correction. The observed crossing was at \(83.2\%\). With \(40\) training cells, even full correction left the benefit too small to offset the loss. Increasing the fraction could still restore complementarity for least squares, but no longer for the neural network (Fig.~\ref{fig:rmodels}).

For six models at two training set sizes each, the pooled historical estimates predicted six combinations with a reversal and six without. All twelve predictions agreed with the pooled held-out results. Across individual splits, \(32\) of \(36\) predictions were correct. The errors were confined to two combinations involving ridge and kernel ridge regression (Fig.~\ref{fig:split-rmodels}). Historical prediction errors thus allow the same condition to be tested across models without separate assumptions about how each model learns.
\clearpage
\subsection{How sampling choices affect training data requirements and test duration}\label{sec:result-design}

If two readings are substitutes, can we omit the later one? At point B in Fig.~\ref{fig:rboundary}, the readings were substitutes, yet extending the test improved predictions under both schemes. KIT in Table~\ref{tab:rsources} illustrates the converse. The readings were complements, yet extending the test worsened both predictions. The interaction compares two gains. Designing an experiment also requires knowing when each gain is positive and whether the retained readings suffice to reach the target accuracy.

\sublead{How many training cells are needed to benefit from the late reading?}
By Eq.~\eqref{eq:rupdate}, for \(0<\lambda\leq1\) the gain is positive if and only if
\[
 A_n>\frac{\lambda}{2-\lambda}\,O_n .
\]
The left side measures how well the late correction compensates for the error of the short test. The right side captures the effect of overcorrection at the chosen fraction. Comparing the margins by which the left side exceeds the right under the two schemes gives Eq.~\eqref{eq:runified}. The same criterion thus tells us whether extending the test helps and which sampling scheme benefits more.

For least squares, Eq.~\eqref{eq:rJL} relates these terms to the information value \(J\) of the late reading and the unexplained variation \(L\), respectively. Suppose further that the standardized residual \(z\) of the late voltage is standard normal and independent of the inputs \(X\) from the short test. Let \(p\) be the number of parameters in the short-test model, including the intercept. For \(J>0\), \(n>p+2\), and finite expectations in the derivation (Supplementary Material~\ref{sec:stheory}), we obtain
\begin{equation}
 G_n(\lambda)>0
 \quad\Longleftrightarrow\quad
 n>p+2+\frac{\lambda}{2-\lambda}\,\frac{L}{J},
 \qquad 0<\lambda\leq 1 .
 \label{eq:rsize}
\end{equation}
Adding an early reading introduces one more coefficient to estimate, which ordinarily raises the sample requirement. Yet the reading can lower \(L/J\) by resolving variation in impedance that the late reading cannot explain. Under full correction, a decrease of more than \(1\) in this ratio offsets the cost of the extra coefficient and lowers the bound on the sample size needed for a positive gain.

In KIT, early sampling reduced \(L/J\) from \(8.56\) to \(2.57\). Equation~\eqref{eq:rsize} predicted a drop in the threshold from \(14\) to \(9\) training cells. On held-out cells, the threshold fell from \(22\) to \(10\). The formula explains why an extra reading can reduce the need for training cells, but it substantially underestimated the number needed without the early reading. When we preserved the empirical joint distribution of voltage and impedance and estimated gains on historical conditions excluded from training, both thresholds matched the held-out results (Supplementary Material~\ref{sec:sresource}).

Let \(b_0\) and \(b_1\) denote the lower bounds on the sample size for a positive gain, so that \(n>b_s\) for scheme \(s\). Under the preceding assumptions, if the early reading adds one coefficient, Eq.~\eqref{eq:rsize} gives
\begin{equation}
 b_0-b_1=\frac{\lambda}{2-\lambda}
 \left(\frac{L_0}{J_0}-\frac{L_1}{J_1}\right)-1 .
 \label{eq:discussion-budget}
\end{equation}
Improving the measurement and applying a smaller correction can therefore partly substitute for one another. When the model already applies only a small fraction of the correction, overcorrection has little influence on prediction. The same reduction in \(L/J\) from early sampling then saves fewer training cells. The value of a change in sampling thus depends on how the model will use the additional reading.

\sublead{Which part of the test can be omitted at a given accuracy?}
Consider the neural network in Fig.~\ref{fig:rmodels}. With \(12\) training cells and the early reading, the root mean squared error at \(3\s\) was \(0.510\,\mo\). Extending the test to \(10\s\) reduced the pooled error to \(0.496\,\mo\), with two of the three splits meeting the \(0.50\,\mo\) target. The small improvement from the late reading was enough to bring the pooled error below the target.

With \(40\) training cells, the scheme without the early reading gained more from the late reading, making the two readings substitutes. Yet omitting the early reading left an error of \(0.622\,\mo\) even at \(10\s\). Retaining it gave an error of \(0.369\,\mo\) after just \(3\s\). The test could therefore end \(7\s\) earlier and still meet the target. Although the readings were substitutes, only the late reading could be omitted without missing the accuracy target.
\clearpage

\begin{figure}[H]
\centering\includegraphics[width=.98\linewidth]{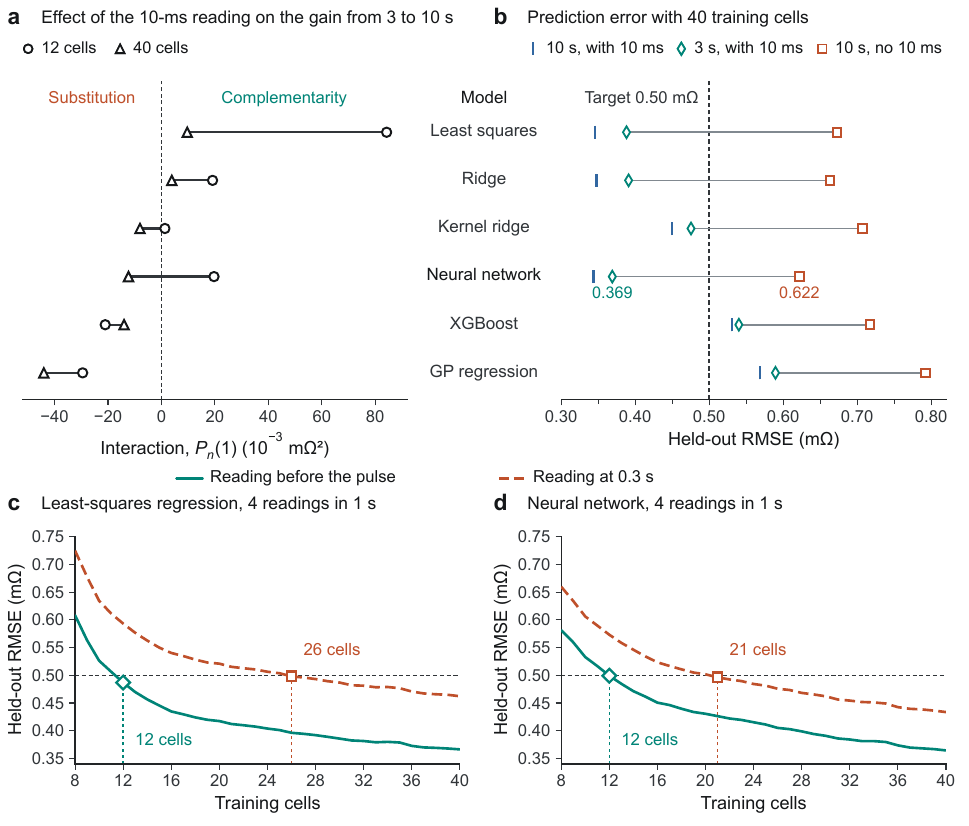}\par
\caption{\caplead{Test duration and number of training cells needed for the same accuracy.} Results pooled across three KIT splits for a root mean squared error of at most \(0.50\,\mo\). (a) Effect of the early reading on the gain from the late reading under full correction. (b) Models trained on \(40\) cells. With the \(10\ms\) reading retained, blue ticks and diamonds show errors at \(10\s\) and \(3\s\), respectively. Squares show errors at \(10\s\) without that reading. (c, d) Four readings per cell over \(1\s\). Squares and diamonds mark the smallest training set size at which the target was met and remained so through \(40\) cells. Table~\ref{tab:sntrain} reports individual splits.}
\label{fig:rtime}
\end{figure}

Figure~\ref{fig:rtime}a,b extends this comparison to six models. For least-squares and ridge regression, the readings remained complementary. Both models nevertheless met the target at \(3\s\) with the early reading, as did kernel ridge regression and the neural network. For XGBoost and Gaussian process regression, the readings were substitutes, yet neither model met the target even at \(10\s\). Whether the test can end early depends on the accuracy of the short test. If even the long test falls short, the available readings cannot tell us how much longer to wait.

\sublead{Can we reduce the training set without taking more readings or extending the test?}
Of four readings over \(1\s\), we kept those at \(10\ms\), \(100\ms\), and \(1\s\) and moved the \(0.3\s\) reading to just before current onset. This gave the model direct access to the voltage change over the first \(10\ms\). Across the three splits, the minimum number of training cells required to meet the target in the pooled results fell from \(26\) to \(12\) for least squares and from \(21\) to \(12\) for the neural network (Fig.~\ref{fig:rtime}c,d).

Without this initial response, the neural network required \(5\) fewer training cells than least squares. Once the response was measured directly, both models required the same number. The difference in sample requirements between models thus depends on which responses the experiment makes directly observable. A comparison based on a single sampling scheme can easily attribute an advantage of the measurement design to the algorithm itself.
\clearpage

\fontsize{10.5}{14.15}\selectfont
\section{Discussion}\label{sec:discussion}
\subsection{When does the information in a measurement improve prediction?}\label{sec:discussion-value}

Even when the late voltage reveals differences in impedance that a short test misses, waiting for that reading need not improve accuracy. The model must learn the relationship between late voltage and impedance from a limited number of training cells. In linear prediction, the expected error on new cells falls only when the information value \(J\) of the additional reading exceeds the increase in learning cost \(K_n\) (Eq.~\eqref{eq:rgain}).

Whether information value alone is a sound basis for choosing measurements depends on how accurately the model can estimate this relationship. Covert et al.~\cite{covert} showed that, under squared loss, a predictor that returns the conditional mean should select the measurement that minimizes the expected conditional variance after observation. In this setting, the more uncertainty a measurement resolves, the lower the prediction error. For regression with finite samples, Breiman and Freedman~\cite{breimanFreedman} showed that adding a variable improves prediction only if the reduction in unexplained variation offsets the cost of estimating the additional parameters.

In feature selection, accounting for overlap helps determine how much new information a variable adds~\cite{brown2012conditional}. Our results show that the readings already available also change the cost of learning to use the new one. Two readings are complementary for prediction when the early reading reduces the learning cost of using the late voltage by more than the value of the information they share, that is, when \(\Delta K_n>S\) (Eq.~\eqref{eq:rinter}). The readings shared information in both KIT and NCR18650B, but only KIT met this condition (Table~\ref{tab:rsources}). In KIT, extending the test still increased prediction error. The increase was substantially smaller when the early reading was available.

Researchers estimating battery state of health from impedance spectra~\cite{zhang} can shorten tests by measuring just a few frequencies~\cite{khanReduced}. Gasper et al.~\cite{gasper2022} found that the best combination of frequencies for estimating capacity varied across models. For two frequencies that share information, one can compare the gain from the second frequency with and without the first. If the two are complementary only in small samples, researchers can repeatedly draw different sets of training cells and test whether retaining the first frequency stabilizes the correction based on the second.

\subsection{How physical measurements change what a model must learn}\label{sec:discussion-physics}

To understand how an early reading can stabilize the late correction, consider which physical processes each reading captures. Park et al.~\cite{parkOED} designed current waveforms using the sensitivity of terminal voltage to electrochemical parameters. Alavi et al.~\cite{alaviTimeDomain2015} fitted impedance models to time-domain responses, and Wildfeuer et al.~\cite{wild} combined time- and frequency-domain measurements to resolve a wider range of relaxation times. Chen et al.~\cite{chen} incorporated the distribution of relaxation times into a neural network to reconstruct impedance spectra from voltage relaxation. For machine learning, how these processes covary across cells is equally important.

In a pulse test, a stable relationship between fast and slow polarization may allow a model to infer the contribution of fast polarization to impedance from the late voltage. Suppose instead that cells with similar slow polarization differ substantially in fast polarization. More training cells can improve the estimate of the average relationship, but that relationship alone cannot distinguish cells with identical late readings. In a small training set, the unresolved differences may also correlate with slow polarization by chance, leading the model to overestimate or underestimate the effect of the late voltage.

Measuring the early voltage helped distinguish cells that the original readings could not separate (Fig.~\ref{fig:rsense}) and stabilized the estimated regression slope for the late voltage. We then isolated the component of the late-voltage regression coefficient aligned with the spectral signature of fast polarization. Fixing this component at its historical estimate substantially narrowed the gap in overcorrection between the two sampling schemes without changing any readings (Fig.~\ref{fig:rmechanism}). Both approaches reduced the model's reliance on chance associations between fast and slow polarization. The early reading helped the model use the late voltage precisely because it revealed differences in impedance that the late voltage could not explain.

Making this relationship easier to learn can reduce the number of training cells required. Under the assumptions of Eq.~\eqref{eq:rJL}, for \(J>0\), the relative mean squared error of the estimated slope conditional on the training inputs is \(L/(JQ)\). Adding training cells generally increases the residual sum of squares \(Q\) of the late voltage. Sampling earlier can instead reduce \(L/J\) if the proportional decrease in unexplained variation \(L\) exceeds that in information value \(J\). The model may then estimate the slope to the same precision with fewer training cells.

With test duration and the number of readings held constant, capturing the voltage change at current onset reduced the number of training cells needed to reach the target accuracy (Fig.~\ref{fig:rtime}c,d). To identify promising sampling times, researchers can look for historical cells with similar late voltages but markedly different impedances and examine when their voltage traces diverge. As more training cells become available and the model learns to infer the contribution of fast polarization more reliably, how much does the early reading still help it use the late voltage?

\subsection{How machine learning changes the value of a physical measurement}\label{sec:discussion-reversal}

The answer also depends on how much of the late correction the model applies. In Fig.~\ref{fig:rboundary}, the early reading left less room for the late correction to help, but it also reduced overcorrection. With more training cells, even the model without the early reading estimated the relationship between fast and slow polarization more reliably. The early reading thus lost some of its advantage in limiting overcorrection. When the reduction in overcorrection could no longer offset the smaller initial gain from the correction, complements became substitutes. Applying a larger fraction of the correction gave overcorrection more weight in the prediction error. The advantage of limiting it could then dominate again, turning substitutes back into complements.

Both reversals occur when the two effects exactly offset each other. Training set size changes their magnitudes, whereas the fraction of the correction applied changes their relative weights. If we hold the fitted models fixed, the relative weight of overcorrection increases strictly with this fraction. Consider the normalized interaction as the fraction approaches zero and again at full correction. If these two values have strictly opposite signs, the interaction reverses exactly once between them. Otherwise, no reversal is possible by varying the fraction alone. For changes in training set size, even under the convergence assumptions of Eq.~\eqref{eq:rasym}, information overlap implies eventual substitution but does not determine the number of reversals.

Predictions on historical cells provide a way to test this relationship. The iLOCO method of Little et al.~\cite{littleILoco} compares prediction errors across four input sets obtained by retaining both features, removing each in turn, and removing both together. Under the same squared loss and refitting procedure, \(P_n(1)\) is the expectation of this error contrast over training sets. Using the squared-error decomposition for weighted predictions~\cite{kroghVedelsby} to eliminate \(\Delta A_n\) from Eq.~\eqref{eq:runified} gives
\begin{equation}
 P_n(\lambda)-\lambda(2-\lambda)P_n(1)
 =-2\lambda(1-\lambda)\,\Delta O_n,\qquad 0<\lambda<1 .
 \label{eq:discussion-contrast}
\end{equation}
If overcorrection is the same under both schemes, the interaction under partial correction is \(\lambda(2-\lambda)\) times that under full correction and retains its sign. The departure from this benchmark allows us to estimate how much overcorrection the early reading prevents. For linear regression and neural networks alike, retaining predictions from all four models on the same validation cells suffices to estimate in advance whether changing the fraction can reverse the interaction. If critical fractions estimated from different splits fall on opposite sides of the intended fraction, the prediction needs to be checked on independent cells (Fig.~\ref{fig:rmodels}).

\Needspace{10\baselineskip}Ciucci et al.~\cite{oed} optimized the duration of impedance measurements subject to a constraint on parameter estimation error. When the constraint is prediction accuracy and two readings are substitutes, which one can we omit? Under full correction, each reading changes the gain from the other by the same amount, yet the costs of omitting them may differ sharply. For the neural network trained on \(40\) cells, the readings were substitutes (Fig.~\ref{fig:rtime}a,b). Retaining the early reading allowed a shorter wait, whereas waiting longer could not compensate for its removal. Each omission must therefore be tested separately against the accuracy target.

Ko and Chen~\cite{ko} examined how sampling interval and signal duration affect impedance reconstruction accuracy across models. Tao et al.~\cite{tao2025} showed that a Transformer could reconstruct broadband impedance spectra from voltage relaxation after charging even at low sampling rates. Sampling design also affects how many training cells a model needs. In Fig.~\ref{fig:rtime}c,d, the neural network required fewer cells than linear regression only when the voltage change at current onset was unavailable. When comparing the numbers of training cells that different algorithms need to reach a given accuracy, researchers should therefore specify which physical responses they measured directly.

\par\addvspace{5pt}\Needspace{15\baselineskip}
\fontsize{10.5}{14.15}\selectfont
\section{Conclusions}\label{sec:conclusions}

Physical measurements determine both the information available to a model and the relationships it must learn from training data. In predicting lithium-ion cell impedance, an early voltage reading can reduce the model's reliance on the association between fast and slow polarization. When the resulting savings in learning cost exceed the value of the information shared by the two readings, the late reading supplies less new information yet yields a larger gain in prediction accuracy.

Machine learning, in turn, changes the value of a physical measurement. An early reading can leave less room for the late correction to improve the prediction while also reducing overcorrection. Training set size affects the magnitudes of these two effects. The fraction of the late correction that the model applies determines their relative weights. The boundary between complementarity and substitution lies where the two effects exactly offset each other. Increasing the training set size and applying a larger fraction of the correction can move the same pair of readings across this boundary in opposite directions. Predictions on historical cells allow researchers to estimate where the interaction will reverse and to identify cases in which changing the fraction alone cannot cause a reversal.

To reach a target accuracy with fewer training cells, researchers can prioritize direct measurements of physical responses that strongly influence the prediction target and are difficult to infer reliably from other signals. As training data accumulate, researchers can reassess which responses the model can now infer reliably and use that knowledge to shorten tests on new cells without sacrificing accuracy.

\phantomsection\addcontentsline{toc}{section}{Data availability}\section*{Data availability}
Table~\ref{tab:sdata} lists the six public datasets used in this study. Supplementary Material~\ref{sec:sdata} describes how we paired pulse records with impedance spectra and divided the cells into training and held-out sets.

\clearpage
\fontsize{10}{12.5}\selectfont
\phantomsection\addcontentsline{toc}{section}{Supplementary Material}
\section*{Supplementary Material}

\setcounter{equation}{0}
\renewcommand{\theequation}{S\arabic{equation}}
\renewcommand{\theHequation}{supp.\arabic{equation}}
\setcounter{subsection}{0}
\setcounter{table}{0}
\setcounter{figure}{0}
\renewcommand{\thefigure}{S\arabic{figure}}
\renewcommand{\theHfigure}{supp.\arabic{figure}}
\renewcommand{\thesubsection}{S\arabic{subsection}}
\renewcommand{\theHsubsection}{supp.\arabic{subsection}}
\renewcommand{\thetable}{S\arabic{table}}
\renewcommand{\theHtable}{supp.\arabic{table}}

\subsection{Data sources, reading selection, and cell splits}\label{sec:sdata}

\begin{table}[H]
\caption{Cells, paired records, and impedance frequencies included from each dataset. Frequency ranges are given by the lowest and highest frequencies used.}\label{tab:sdata}
\centering
{\fontsize{10.5}{13.4}\selectfont\setlength{\tabcolsep}{3pt}\renewcommand{\arraystretch}{1.14}
\begin{tabular*}{\linewidth}{@{\extracolsep{\fill}}lrrrrl@{}}
\toprule
Data source & Cells & Records & Frequency range (\(\mathrm{Hz}\)) & Frequencies & Held-out scheme\\
\midrule
KIT, version 2~\cite{luh,kit} & \(228\)&\(15\,746\)&\(0.050\) to \(10.00\)&\(10\)& Rotating within condition\\
BatDat~\cite{tang} & \(16\)&\(222\)&\(1.15\) to \(7.66\)&\(8\)& Leave one cell out\\
NCR18650B~\cite{panasonic} & \(92\)&\(92\)&\(0.04962\) to \(11.05\)&\(10\)& Fixed split\\
CALB~\cite{calb} & \(11\)&\(33\)&\(0.052\) to \(9.93\)&\(17\)& Leave one cell out\\
Molicel P42A~\cite{p42a} & \(12\)&\(12\)&\(0.052\) to \(9.97\)&\(17\)& Leave one cell out\\
ALBATROSS~\cite{albatross} & \(37\)&\(37\)&\(0.100\) to \(9.77\)&\(13\)& Leave one cell out\\
\bottomrule
\end{tabular*}}
\end{table}

\sublead{Pairing KIT pulses and impedance spectra.}
We selected records with measured temperatures between \(23\) and \(27\,^{\circ}\mathrm C\) and analyzed each state of charge separately (\(10\%\), \(30\%\), \(50\%\), \(70\%\), and \(90\%\)). For each cell and state of charge, we paired the first qualifying pulse at each checkup with the impedance spectrum measured before that pulse. At all sampling times in Table~\ref{tab:mpaired}, the measured current differed from \(1\,\mathrm A\) by less than \(0.03\,\mathrm A\). The KIT frequencies were \(0.05\), \(0.1\), \(0.2083\), \(0.5\), \(1\), \(2.0833\), \(3.125\), \(5\), \(6.7568\), and \(10\hz\). We used the closest measured frequencies for NCR18650B and all available frequencies from \(0.05\) to \(10\hz\) for the other datasets. We retained the original frequencies in each dataset.

\sublead{Sampling times in the other datasets.}
For NCR18650B, BatDat, CALB, and P42A, we used samples \(1\), \(10\), and \(30\) under load after the current step as the baseline readings and sample \(100\) as the late reading. The early reading immediately preceded the step, about \(10.00\) to \(10.09\s\) before the late reading. The voltage change from this early reading to the first sample under load includes the instantaneous ohmic drop. In KIT, both readings defining the voltage change from \(10\) to \(100\ms\) followed current onset. For ALBATROSS, we kept the first cell tested on each channel. We used voltages at \(30\), \(60\), and \(120\s\) during a \(1\,\mathrm C\) discharge, with early and late readings at \(0\) and \(300\s\), respectively. We paired these readings with impedance measured after discharge.

NCR18650B used a positive current step. Following the original grouping, we used \(46\) cells for the historical estimate and another \(46\) for evaluation. BatDat used a positive step from rest to approximately \(0.3\,\mathrm A\). Cells \(4\) and \(5\) shared an impedance spectrum at checkup \(8\), so we excluded both records. For CALB, we fitted separate models at \(40\%\), \(60\%\), and \(80\%\) state of charge using \(1\,\mathrm C\) discharge pulses at \(25\,^{\circ}\mathrm C\). For P42A at \(40\,^{\circ}\mathrm C\), we paired pulses at \(77.1\%\) to \(77.5\%\) state of charge with impedance measured on the same cell at \(80\%\) state of charge. The measurements were \(12\) to \(17\) days apart.

\sublead{KIT historical dataset and held-out cells.}
Within each aging condition, we held out each of the three cells in turn. The other \(152\) cells formed the historical dataset for that split. All records from a cell stayed together. We sampled one historical cell from each of \(n\) distinct conditions and one checkup per cell at each state of charge. The four sampling schemes used the same records. We evaluated the models on held-out cells from the remaining \(76-n\) conditions. As \(n\) increased, we added conditions in the same random order, so the set of evaluation conditions also changed. The current reversal experiment in Fig.~\ref{fig:rmechanism} used a separate split by aging condition (Supplementary Material~\ref{sec:sphysics}).

\clearpage
\subsection{Information value and learning cost over the historical distribution}\label{sec:sestimate}

For a given split and state of charge, let \(H\) contain \(N_H\) historical cells, with \(m_i\) paired records for cell \(i\). For inputs \(U\) and predictor \(h\), define
\[
 R_H(h;U)=\frac{1}{N_H}\sum_{i=1}^{N_H}\frac{1}{m_i}
 \sum_{j=1}^{m_i}\norm{Y_{ij}-h(U_{ij})}^2,\qquad
 \norm{v}^2=\frac{1}{F}\sum_{k=1}^{F}v_k^2 .
\]
Here \(Y_{ij}\) contains the negative imaginary part of impedance at \(F\) frequencies. Let \(R_H^*(U)\) be the minimum of \(R_H\) over linear predictors with an intercept. If \(h_{T,U}\) is fitted on training subset \(T\) and \(\E_T\) averages over subsets, then
\[
\begin{aligned}
 \widehat J &= R_H^*(X)-R_H^*(X,W),\\
 \widehat{\mathcal E}_n(U)&=\E_T R_H(h_{T,U};U)-R_H^*(U),\\
 \widehat K_n&=\widehat{\mathcal E}_n(X,W)-\widehat{\mathcal E}_n(X).
\end{aligned}
\]
Here \(X\) denotes the short-test inputs and \(W\) the late voltage increment. We evaluated the reference fits and the models trained on subsets over the full historical distribution, including the cells in each training set. We computed \(\widehat J-\widehat K_n\) with and without the early reading and took the difference. On held-out cells, we obtained the same contrast directly from the four mean squared errors in Table~\ref{tab:mpaired}.

For the KIT comparison with \(12\) training cells (Section~\ref{sec:result-value}) and the training threshold (Section~\ref{sec:result-design}), we drew \(4\,096\) training sets per split and state of charge to estimate mean error on historical cells and another \(512\) for held-out evaluation. In Table~\ref{tab:rsources}, each fit used \(8\) cells. Both KIT estimates used the same \(512\) training sets. We drew \(2\,048\) sets per split for NCR18650B, BatDat, and ALBATROSS and enumerated all subsets for CALB and P42A. We weighted splits and states of charge equally.

\subsection{Polarization-spectrum projection and equal-budget comparison}\label{sec:sphysics}

\sublead{Spectral signature of fast polarization.}
Let \(\tau\) denote the relaxation time of fast polarization. We evaluated the impedance response in Eq.~\eqref{eq:rkernel} at each frequency to obtain the spectral signature \(q\) and normalized it to \(\norm q=1\) under the frequency-averaged inner product. In Fig.~\ref{fig:rsense}, we chose the \(\tau\) at which the voltage increment from \(10\) to \(100\ms\) is most sensitive. We projected the long-test impedance residuals onto \(q\) and its orthogonal complement and averaged the squared lengths of the two projections separately. The first measures variation aligned with the specified spectral shape. In Fig.~\ref{fig:rsense}c--e, we regressed the late voltage and impedance separately on the short-test inputs and standardized the late voltage residuals using their historical standard deviation for each scheme. We re-estimated the slopes for each training set.

Figure~\ref{fig:rsense}b gives equal weight to ten frequencies, five states of charge, and three splits. Figure~\ref{fig:rsense}c--e uses \(2\,116\) records at \(50\%\) state of charge from the \(152\) historical cells in the first split. Under the original scheme, \(403\) pairs of records from different cells had identical voltage increments in every interval. We circled the pair with the largest difference in the early increment to illustrate what the original readings could not distinguish. The fits include all off-scale points. We sampled \(12\) cells in each of \(4\,096\) paired draws. The histogram of slopes uses a bin width of \(0.05\,\mo\).

\sublead{Matching criteria.}
We considered four constant-current segments starting at \(0\), \(10\), \(30\), and \(90\s\) in the KIT pulse sequence, with currents of \(+1\), \(-1\), \(+1\), and \(-1\,\mathrm A\), respectively. We measured time from the start of each segment. Candidate early readings occurred at \(10\), \(30\), or \(100\ms\). We selected four subsequent readings in chronological order from the times available within the segment (\(0.1\), \(0.3\), \(1\), \(3\), \(10\), \(30\), and \(60\s\)). If the first shared reading occurred at time \(a\), we defined a common spectral signature of fast polarization for both schemes using the voltage change from \(10\ms\) to \(a\).

Let \(J_{\mathrm I}\) and \(J_{\mathrm{II}}\) be the information values of the late reading under the two schemes. We required both their relative difference \(2(J_{\mathrm I}-J_{\mathrm{II}})/(J_{\mathrm I}+J_{\mathrm{II}})\) and its central \(90\%\) interval from paired resampling of historical conditions to lie within \([-10\%,10\%]\). For each early reading, we measured the reduction in residual variation along the fast polarization signature relative to the same long test without the first reading. The two reductions had to differ by at least \(10\%\) of the total residual variation in this reference test. We selected the eligible pair with the largest such percentage.

\newpage
\sublead{Fixing the coefficient along the spectral signature of fast polarization.}
The two selected schemes shared readings at \(0.1\), \(3\), \(10\), and \(60\s\) after current reversal. For Fig.~\ref{fig:rmechanism}, we used \(50\) conditions for selection and training and the remaining \(26\) for evaluation. For each scheme, let \(\widehat b_T\) and \(b_H\) denote the coefficient vectors for late voltage fitted to the training set and the corresponding historical dataset, respectively. We replaced
\[
 \widehat b_T\quad\text{with}\quad
 \widehat b_T+\ip{b_H-\widehat b_T}{q}q .
\]
Only the component along \(q\) changes. All other components, short-test predictions, and late voltage residuals retain their fitted values. We used this comparison with the full historical dataset solely to identify the source of variability in the correction. Holding evaluation records fixed, we decomposed predictions from \(512\) paired training sets using Eq.~\eqref{eq:rdecomp}. We performed \(4\,000\) paired bootstrap draws by aging condition in each of the historical and held-out groups, following the bootstrap procedure of Efron~\cite{efron}. Pointwise \(95\%\) percentile intervals describe variation across held-out conditions for the given historical data and fitted models.

\subsection{Estimating interaction direction and critical conditions}\label{sec:sboundary}

For Fig.~\ref{fig:rboundary}, we estimated the interaction using only historical conditions outside the current training set. Within each condition, a fixed ordering by condition and split determined which of the two historical cells to use. For each checkup, let \(f\) be the short-test prediction and \(d\) the long-test prediction minus \(f\). We averaged \(\ip{Y-f}{d}\) and \(\ip{f+d-Y}{d}\) within each cell and then equally across conditions, \(512\) training sets, states of charge, and splits to obtain \(\widehat A_n\) and \(\widehat O_n\).

At each training size, we took the differences between schemes and used Eq.~\eqref{eq:runified} to predict the sign of the interaction at a given correction fraction. When a sign change was possible, we calculated the critical fraction from Eq.~\eqref{eq:rc}. For held-out cells, we predicted \(f+\lambda d\) and computed the reduction in error relative to each short test. At \(\lambda=0.25\), we recorded the first integer training size from \(8\) to \(40\) at which the interaction switched from positive to negative. At \(n=40\), we compared the intersections of the gain curves for \(0<\lambda<1\). Rotating splits and nested training sets reuse cells. The number of draws counts model fits. Table~\ref{tab:sdata} gives the number of independent cells.

In Fig.~\ref{fig:rboundary}b, from A to B, \(\Delta O_n/7\) decreases from \(13.23\) to \(2.34\), while \(\Delta A_n\) decreases from \(8.37\) to \(6.74\). All values are in units of \(10^{-3}\,\sq\). With \(12\) training cells in the third split, the critical fractions from the historical estimate and held-out results were \(27.1\%\) and \(10.3\%\), respectively, falling on opposite sides of \(25\%\). This led to an incorrect prediction of the interaction direction at point A.

\subsection{Regression models and comparisons at a fixed accuracy}\label{sec:smodels}

All six models used the same training and evaluation records. We fitted least squares separately at each frequency. The ridge penalties were \(0.001\), \(0.01\), \(0.1\), \(1\), and \(10\). Kernel ridge regression used a radial basis function kernel \(\exp(-\gamma\|x-x'\|_2^2/d_x)\), where \(d_x\) is the input dimension, with \(\gamma\) set to \(0.05\) or \(0.5\) and penalties of \(0.001\), \(0.01\), or \(0.1\). The feedforward neural network had one hidden layer with \(12\) units, a hyperbolic tangent activation, and a direct linear connection from input to output. We trained it with Adam~\cite{adam} for \(32\), \(64\), or \(128\) steps using a learning rate of \(0.025\) and weight decay of \(0.0002\). For ridge regression, kernel ridge regression, and the neural network, we selected hyperparameters by fourfold cross-validation~\cite{stone1974cross} using identical splits of the training cells and mean squared error in the original units. We then refitted each model on all training cells.

We fitted multi-output regression trees in XGBoost using squared loss and the histogram algorithm. We centered each frequency separately and shared tree splits across frequencies. We used a tree depth of \(2\), a learning rate of \(0.2\), and \(20\) boosting rounds, setting both the quadratic penalty on leaf weights and the minimum child weight to \(1\). Gaussian process regression predicted each frequency independently with a shared Mat\'ern \(3/2\) kernel and Euclidean distances divided by \(\sqrt{d_x}\). We maximized the joint log marginal likelihood over length scales of \(0.5,1,2,4,8\) and noise-to-signal variance ratios of \(0.001,0.01,0.1\). We standardized inputs for ridge and kernel ridge regression and both inputs and outputs for the neural network and Gaussian process regression, using only the corresponding training data.

We drew \(512\) training sets per split and state of charge for Figs.~\ref{fig:rmodels} and \ref{fig:rtime}a,b. Both four-reading schemes in Fig.~\ref{fig:rtime}c,d and Table~\ref{tab:sntrain} used the first \(128\) permutations. We averaged mean squared errors across splits before taking the square root. We identified two thresholds, one for positive mean gain under full correction and one for root mean squared error at or below \(0.50\,\mo\). Each threshold was the smallest training size meeting its criterion at that and all larger sizes tested. Here \(n\) counts cells per fit. Test duration runs from current onset to the final reading, excluding rest and preparation.

\clearpage
\subsection{Split-specific checks of interaction reversal and training-sample requirements}\label{sec:splitchecks}

Figure~\ref{fig:rmodels} uses historical estimates pooled across three splits to predict a change in sign. We also estimated the critical fraction for each split and compared it with the corresponding held-out result. The historical sets overlap, so the comparisons show how sensitive the predictions are to partitioning the same cells differently.

\begin{figure}[H]
\centering\includegraphics[width=\linewidth]{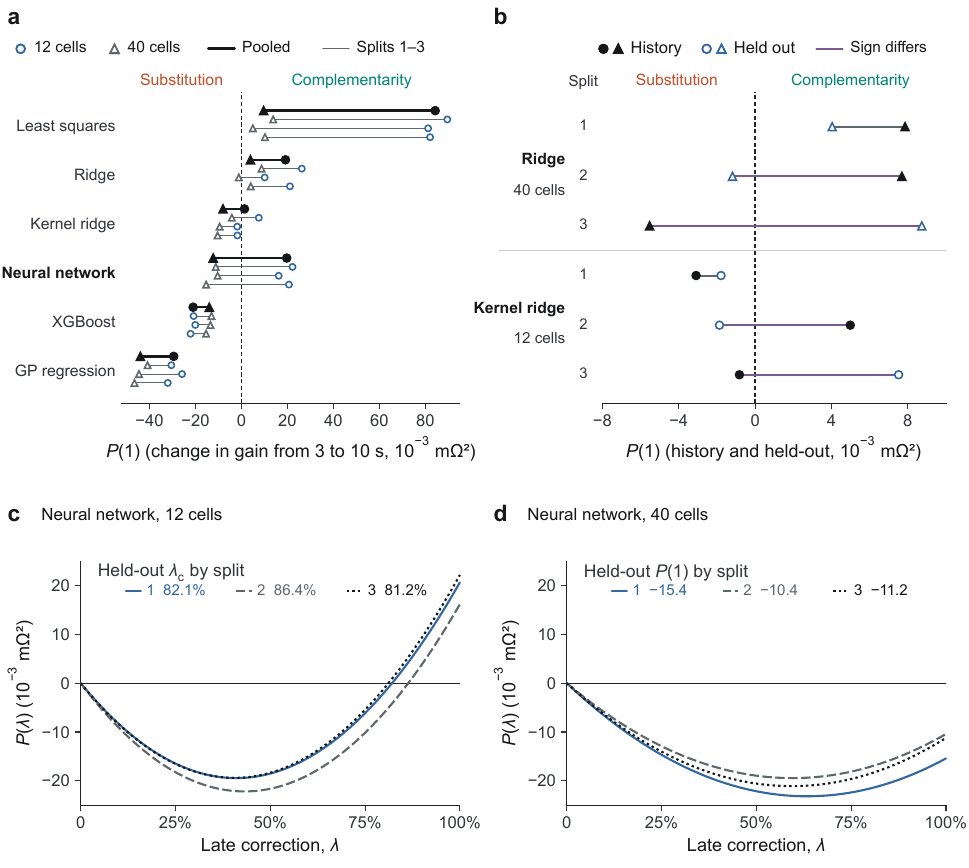}\par
\caption{\caplead{Two combinations of model and training set size accounted for all four errors in predicting reversals.} (a) Held-out interaction \(P_n(1)\) under full correction. Circles and triangles indicate \(12\) and \(40\) training cells, respectively. Thick lines connect means across the three splits. Thin lines below each mean show splits \(1\) to \(3\). (b) Historical estimates and held-out results by split for the two combinations in which the sign of the interaction varied. Purple lines connect estimates and observations of opposite signs. (c, d) Held-out interactions for the neural network. With \(12\) training cells, the critical fraction varies across splits. With \(40\), no reversal occurs in any split.}
\label{fig:split-rmodels}
\end{figure}

Table~\ref{tab:figfive-root} gives the critical fraction for each split, and Table~\ref{tab:figfive-P100} gives the interaction under full correction. For the pooled estimate, we averaged the error moments across splits before applying Eq.~\eqref{eq:rc}. The pooled curves can therefore intersect even when the curves for an individual split do not.

\clearpage
\begin{table}[!tbp]
\centering
\caption{Critical fraction of the correction applied, \(\lambda_{\mathrm c}\) (\(\%\)), for six models.}\label{tab:figfive-root}
{\fontsize{10.5}{12.6}\selectfont\setlength{\tabcolsep}{2.0pt}\renewcommand{\arraystretch}{1.08}
\begin{tabular*}{\linewidth}{@{\extracolsep{\fill}}lcrrrrrrrr@{}}
\toprule
& &\multicolumn{2}{c}{Split 1}&\multicolumn{2}{c}{Split 2}&\multicolumn{2}{c}{Split 3}&\multicolumn{2}{c}{Pooled}\\
\cmidrule(lr){3-4}\cmidrule(lr){5-6}\cmidrule(lr){7-8}\cmidrule(l){9-10}
Model & \(n\) & Hist. & Held-out & Hist. & Held-out & Hist. & Held-out & Hist. & Held-out\\
\midrule
Least-squares regression & \(12\) & \(5.8\) & \(15.1\) & \(12.7\) & \(23.7\) & \(27.1\) & \(10.3\) & \(16.1\) & \(16.6\) \\
 & \(40\) & \(28.4\) & \(53.3\) & \(46.2\) & \(80.8\) & \(92.4\) & \(36.9\) & \(59.7\) & \(58.3\) \\
\addlinespace[1.5pt]
Ridge regression & \(12\) & \(52.4\) & \(60.2\) & \(69.8\) & \(82.4\) & \(73.1\) & \(52.8\) & \(65.9\) & \(65.4\) \\
 & \(40\) & \(29.4\) & \(66.6\) & \(\color{rust}\mathbf{43.5}\) & {\color{rust}\bfseries ---} & {\color{rust}\bfseries ---} & \(\color{rust}\mathbf{38.2}\) & \(76.6\) & \(72.6\) \\
\addlinespace[1.5pt]
Kernel ridge regression & \(12\) & --- & --- & \(\color{rust}\mathbf{96.0}\) & {\color{rust}\bfseries ---} & {\color{rust}\bfseries ---} & \(\color{rust}\mathbf{93.9}\) & \(99.7\) & \(98.9\) \\
 & \(40\) & --- & --- & --- & --- & --- & --- & --- & --- \\
\addlinespace[1.5pt]
Neural network & \(12\) & \(79.5\) & \(82.1\) & \(82.3\) & \(86.4\) & \(87.0\) & \(81.2\) & \(83.0\) & \(83.2\) \\
 & \(40\) & --- & --- & --- & --- & --- & --- & --- & --- \\
\addlinespace[1.5pt]
XGBoost & \(12\) & --- & --- & --- & --- & --- & --- & --- & --- \\
 & \(40\) & --- & --- & --- & --- & --- & --- & --- & --- \\
\addlinespace[1.5pt]
Gaussian process regression & \(12\) & --- & --- & --- & --- & --- & --- & --- & --- \\
 & \(40\) & --- & --- & --- & --- & --- & --- & --- & --- \\
\bottomrule
\end{tabular*}}
\par\vspace{3pt}\begin{minipage}{\linewidth}\fontsize{10.5}{13.2}\selectfont
Hist. denotes the historical estimate.
An em dash indicates that the interaction does not change sign within \(0<\lambda<1\). For the pooled three-split result, error moments were first averaged with equal weights, and the critical fraction was then calculated. Red bold entries identify the four comparisons in which the historical estimate and held-out result disagreed on whether reversal occurred.
\end{minipage}
\end{table}

\begin{table}[!tbp]
\centering
\caption{Interaction \(P_n(1)\) when the full late correction is applied (\(10^{-3}\,\sq\)).}\label{tab:figfive-P100}
{\fontsize{10.5}{12.6}\selectfont\setlength{\tabcolsep}{2.0pt}\renewcommand{\arraystretch}{1.08}
\begin{tabular*}{\linewidth}{@{\extracolsep{\fill}}lcrrrrrrrr@{}}
\toprule
& &\multicolumn{2}{c}{Split 1}&\multicolumn{2}{c}{Split 2}&\multicolumn{2}{c}{Split 3}&\multicolumn{2}{c}{Pooled}\\
\cmidrule(lr){3-4}\cmidrule(lr){5-6}\cmidrule(lr){7-8}\cmidrule(l){9-10}
Model & \(n\) & Hist. & Held-out & Hist. & Held-out & Hist. & Held-out & Hist. & Held-out\\
\midrule
Least-squares regression & \(12\) & \(+80.49\) & \(+82.06\) & \(+91.45\) & \(+81.19\) & \(+81.58\) & \(+89.55\) & \(+84.51\) & \(+84.26\) \\
 & \(40\) & \(+13.59\) & \(+10.19\) & \(+12.52\) & \(+4.95\) & \(+2.12\) & \(+13.78\) & \(+9.41\) & \(+9.64\) \\
\addlinespace[1.5pt]
Ridge regression & \(12\) & \(+23.35\) & \(+21.07\) & \(+17.69\) & \(+10.07\) & \(+15.94\) & \(+26.24\) & \(+18.99\) & \(+19.12\) \\
 & \(40\) & \(+7.86\) & \(+4.04\) & \(\color{rust}\mathbf{+7.69}\) & \(\color{rust}\mathbf{-1.19}\) & \(\color{rust}\mathbf{-5.53}\) & \(\color{rust}\mathbf{+8.73}\) & \(+3.34\) & \(+3.86\) \\
\addlinespace[1.5pt]
Kernel ridge regression & \(12\) & \(-3.10\) & \(-1.79\) & \(\color{rust}\mathbf{+4.99}\) & \(\color{rust}\mathbf{-1.87}\) & \(\color{rust}\mathbf{-0.82}\) & \(\color{rust}\mathbf{+7.52}\) & \(+0.36\) & \(+1.29\) \\
 & \(40\) & \(-12.46\) & \(-10.41\) & \(-4.72\) & \(-9.52\) & \(-10.53\) & \(-4.18\) & \(-9.24\) & \(-8.04\) \\
\addlinespace[1.5pt]
Neural network & \(12\) & \(+22.55\) & \(+20.64\) & \(+22.13\) & \(+16.17\) & \(+15.31\) & \(+22.18\) & \(+19.99\) & \(+19.66\) \\
 & \(40\) & \(-13.60\) & \(-15.40\) & \(-6.92\) & \(-10.40\) & \(-17.36\) & \(-11.21\) & \(-12.63\) & \(-12.34\) \\
\addlinespace[1.5pt]
XGBoost & \(12\) & \(-20.03\) & \(-22.18\) & \(-19.98\) & \(-20.11\) & \(-22.22\) & \(-20.86\) & \(-20.75\) & \(-21.05\) \\
 & \(40\) & \(-12.66\) & \(-15.42\) & \(-12.77\) & \(-13.54\) & \(-16.60\) & \(-13.05\) & \(-14.01\) & \(-14.00\) \\
\addlinespace[1.5pt]
Gaussian process regression & \(12\) & \(-29.21\) & \(-32.09\) & \(-24.35\) & \(-25.87\) & \(-33.76\) & \(-30.52\) & \(-29.11\) & \(-29.50\) \\
 & \(40\) & \(-43.61\) & \(-46.59\) & \(-42.99\) & \(-44.58\) & \(-47.09\) & \(-40.89\) & \(-44.56\) & \(-44.02\) \\
\bottomrule
\end{tabular*}}
\par\vspace{3pt}\begin{minipage}{\linewidth}\fontsize{10.5}{13.2}\selectfont
Hist. denotes the historical estimate.
The interaction is the difference in late-measurement gain with and without the early \(10\ms\) voltage reading. Both \(\Delta A\) and \(\Delta O\) are positive in every group. Therefore, \(P_n(1)>0\) indicates exactly one reversal, whereas \(P_n(1)\leq 0\) indicates no reversal. Red bold entries correspond to the four comparisons in Table~\ref{tab:figfive-root}.
\end{minipage}
\end{table}

\begin{table}[!tbp]
\centering
\caption{Unscaled values of the quantities in Table~\ref{tab:rsources} (\(\sq\)). Each fit used \(8\) training cells. Values are shown to three significant digits.}\label{tab:sraw}
{\fontsize{10.5}{13}\selectfont\setlength{\tabcolsep}{1.6pt}\renewcommand{\arraystretch}{1.23}
\begin{tabular*}{\linewidth}{@{\extracolsep{\fill}}l S[table-format=1.2e-1,retain-zero-exponent=true] *{5}{S[table-format=-1.2e-1,retain-zero-exponent=true]}@{}}
\toprule
 & {Short-test baseline} &\multicolumn{2}{c}{Historical estimate}&\multicolumn{3}{c}{Held-out evaluation}\\
\cmidrule(lr){2-2}\cmidrule(lr){3-4}\cmidrule(l){5-7}
Dataset & {\(R_0\)} & {\(J_1-J_0\)} & {\(\widehat P_n\)} & {\(G_{0,n}\)} & {\(G_{1,n}\)} & {\(P_n\)}\\
\midrule
KIT & 9.26e-1 & -9.47e-3 & 1.67e-1 & -2.33e-1 & -6.44e-2 & 1.68e-1 \\
BatDat & 6.48e1 & -7.08e-2 & 1.73e0 & -1.33e1 & -1.13e1 & 2.04e0 \\
P42A & 1.75e-3 & 5.40e-6 & -1.59e-4 & -6.33e-4 & -1.24e-3 & -6.02e-4 \\
ALBATROSS & 3.44e-1 & 1.33e-3 & -8.21e-2 & -1.28e-1 & -2.45e-1 & -1.17e-1 \\
NCR18650B & 2.43e-3 & -1.13e-5 & -2.73e-4 & -4.80e-4 & -8.75e-4 & -3.95e-4 \\
CALB & 3.32e-5 & -5.36e-7 & -7.50e-6 & -1.76e-5 & -5.24e-5 & -3.48e-5 \\
\bottomrule
\end{tabular*}}
\par\vspace{3pt}\begin{minipage}{\linewidth}\fontsize{10.5}{13.2}\selectfont
The quantities in Table~\ref{tab:rsources} are expressed as percentages of the held-out short-test mean squared error \(R_0\) without the early voltage reading. This conversion is for presentation only. Predictions and differences were calculated from unrounded values.
\end{minipage}
\end{table}

\begin{table}[!tbp]
\centering
\caption{Minimum number of training cells required to meet the \(0.50\,\mo\) accuracy target when measuring through \(1\s\) and taking four voltage readings per cell.}\label{tab:sntrain}
{\fontsize{10.5}{13.2}\selectfont\setlength{\tabcolsep}{2.5pt}\renewcommand{\arraystretch}{1.23}
\begin{tabular*}{\linewidth}{@{\extracolsep{\fill}}l *{8}{c}@{}}
\toprule
 & \multicolumn{4}{c}{Sampling \(0.3\s\) after pulse onset} & \multicolumn{4}{c}{Sampling before pulse onset}\\
\cmidrule(lr){2-5}\cmidrule(l){6-9}
Model & Split 1 & Split 2 & Split 3 & Pooled & Split 1 & Split 2 & Split 3 & Pooled\\
\midrule
Least-squares regression & \(25\) & \(27\) & \(27\) & \(\mathbf{26}\) & \(11\) & \(13\) & \(12\) & \(\mathbf{12}\)\\
Ridge regression & \(25\) & \(28\) & \(28\) & \(\mathbf{26}\) & \(11\) & \(12\) & \(12\) & \(\mathbf{12}\)\\
Kernel ridge regression & --- & --- & --- & --- & \(28\) & \(35\) & \(32\) & \(\mathbf{31}\)\\
Neural network & \(19\) & \(23\) & \(21\) & \(\mathbf{21}\) & \(11\) & \(13\) & \(13\) & \(\mathbf{12}\)\\
XGBoost & --- & --- & --- & --- & --- & --- & --- & ---\\
Gaussian process regression & --- & --- & --- & --- & --- & --- & --- & ---\\
\bottomrule
\end{tabular*}}
\par\vspace{3pt}\begin{minipage}{\linewidth}\fontsize{10.5}{13.2}\selectfont
The other three sampling times were fixed at \(10\ms\), \(100\ms\), and \(1\s\). Over the integer range from \(8\) to \(40\) cells, all tested sizes at or above the value shown in the table had a held-out root mean squared error at or below the target. The pooled threshold was recalculated after taking the square root of mean squared error averaged across the three splits. A dash indicates that the criterion was not met within the tested range.
\end{minipage}
\end{table}

\clearpage
\subsection{Deriving the training sample requirement from the polarization response}\label{sec:stheory}

\sublead{Time- and frequency-domain sensitivity.}
We differentiated both responses in Eq.~\eqref{eq:rkernel} with respect to \(\tau\). For \(0<t_a<t_b\) and \(\nu>0\), their unique maxima occur at
\[
 \tau_V=\frac{t_b-t_a}{\ln(t_b/t_a)},\qquad \tau_Z=\frac{1}{2\pi\nu}.
\]
For intervals from \(10\) to \(100\ms\) and from \(3\) to \(10\s\), \(\tau_V\) is approximately \(39\ms\) and \(5.81\s\), respectively. At \(5\hz\), \(\tau_Z\) is approximately \(32\ms\). These peak values describe relative measurement sensitivity. The contribution of each process to the observed signal also depends on polarization strength.

\sublead{Covariance of polarization strengths and information value.}
Let \(\widetilde r\) be the residual of polarization-resistance vector \(r\) after its population linear prediction from short-test inputs \(X\) is removed. By additivity and homogeneity of linear projection, \(\widetilde Y=H\widetilde r\) and \(\widetilde W=k^\top\widetilde r\). When \(k^\top\Sigma_X k>0\),
\[
 z=\frac{k^\top\widetilde r}{\sqrt{k^\top\Sigma_X k}},\qquad
 \E(z\widetilde Y)=\frac{H\Sigma_X k}{\sqrt{k^\top\Sigma_X k}},\qquad
 \E[\widetilde Y\widetilde Y^\top]=H\Sigma_X H^\top .
\]
Taking the frequency-averaged squared norm of the second expression and the trace of the third expression divided by the number of frequencies, then substituting into Eq.~\eqref{eq:rspectrum}, gives Eq.~\eqref{eq:rpolar}. If the residual voltage variance is zero, the late reading is linearly representable by the existing inputs and \(J=0\).

\sublead{Estimation error in the slope for late voltage.}
Regress training-set \(z\) on \(X\), and let the residuals be \(u_i\), with \(Q=\sum_i u_i^2\). Assume cells are independent and identically distributed, the design matrix has full column rank, and the conditional mean of \(\epsilon\) given \(X,z\) is zero with conditional mean square \(L\). From the least-squares normal equations and independence of errors across cells, when \(J>0\),
\begin{equation}
 \widehat\beta-\beta=\frac{\sum_i u_i\epsilon_i}{Q},\qquad
 \frac{\E\big[\norm{\widehat\beta-\beta}^2\mid\mathcal X\big]}{\norm{\beta}^2}
 =\frac{D}{Q},\qquad D=\frac{L}{J},
 \label{eq:rslope}
\end{equation}
where \(\mathcal X\) denotes all inputs in the training set. This uses \(\E[\norm{\sum_i u_i\epsilon_i}^2\mid\mathcal X]=QL\) and \(\norm{\beta}^2=J\).

Under the conditions of Eq.~\eqref{eq:rslope}, fit the regression of \(z\) on \(X\) using the training set and denote its residual on a new cell by \(w\). The long- and short-test least-squares fits on the same training set give \(d=w\widehat\beta\) and \(Y-f=w\beta+\eta\), where \(\eta\) is the residual on the new cell after fitting \(\epsilon\) on \(X\). Conditional on all inputs, both \(\eta\) and \(\widehat\beta-\beta\) have zero means. Under the homoscedasticity assumption and because \(u=(u_i)\) is orthogonal to each column of training-set \(X\), their conditional expected inner product is also zero. Substitution into Eq.~\eqref{eq:rupdate} gives \(A_n=\E[w^2]J\) and \(B_n=\E[w^2]J+\E[w^2/Q]L\). Their difference yields \(O_n\) in Eq.~\eqref{eq:rJL}.

\sublead{Training-sample condition for positive gain.}
In addition to the conditions of Eq.~\eqref{eq:rslope}, suppose that \(z\) is standard normal and independent of \(X\). Let \(p\) be the number of parameters in the short-test model, including the intercept, and assume \(n>p+2\). Conditional on the training inputs \(X\), the residual sum of squares \(Q\) has a chi-squared distribution with \(n-p\) degrees of freedom and is independent of the fitted coefficients and the inputs for a new cell. Thus \(\E[w^2/Q]=\E[w^2]/(n-p-2)\). For \(J>0\) and finite expectations, substitution into Eq.~\eqref{eq:rJL} gives the gain from the late reading
\[
 G_n(\lambda)=\lambda(2-\lambda)\E[w^2]\left(J-\frac{\lambda}{2-\lambda}\frac{L}{n-p-2}\right).
\]
Requiring the expression in parentheses to be positive gives Eq.~\eqref{eq:rsize}. If the early reading adds one parameter, subtracting the sample-size lower bounds for the two schemes gives Eq.~\eqref{eq:discussion-budget}. Normality and independence are used to obtain an explicit expression for \(\E[w^2/Q]\). Equations~\eqref{eq:runified} and~\eqref{eq:rc} do not require either assumption.

\clearpage
\subsection{Decomposition of overcorrection and fixed-coefficient comparison}\label{sec:sfluct}

For a fixed held-out record, let \(\bar f\) and \(\bar d\) be the means across training sets \(T\) of the short-test prediction \(f\) and late correction \(d\). Since \(O=\E\ip{f+d-Y}{d}\), write each prediction as its mean plus its deviation. The deviations average to zero over training sets, giving
\begin{equation}
 O=\underbrace{\E\ip{\bar f+\bar d-Y}{\bar d}}_{\text{contribution from mean prediction}}
  +\underbrace{\E\!\left[\operatorname{Var}_T(d)+\operatorname{Cov}_T(f,d)\right]}_{\text{contribution from changing training cells}} .
 \label{eq:rdecomp}
\end{equation}
Here, \(\operatorname{Var}_T(d)=\E_T\norm{d-\bar d}^2\) and \(\operatorname{Cov}_T(f,d)=\E_T\ip{f-\bar f}{d-\bar d}\). The outer expectation gives equal weight to held-out records by condition. If the original prediction and correction fluctuate in the same direction, covariance increases the effect of correction variance. Opposing fluctuations offset part of that effect.

All differences below are computed as the value for the \(30\ms\) scheme minus that for the \(10\ms\) scheme and are expressed in units of \(10^{-3}\,\sq\). With \(12\) training cells, the difference in overcorrection was \(33.62\). The mean prediction contributed \(4.22\), and variation across training sets accounted for \(29.40\) (\(87.4\%\)). Fixing the coefficient along the spectral signature of fast polarization (Supplementary Material~\ref{sec:sphysics}) reduced the difference to \(2.17\), with a pointwise \(95\%\) interval of \([1.06,3.53]\). With \(40\) training cells, the original difference was \(2.83\), of which \(68.5\%\) arose from variation across training sets. Fixing the coefficient reduced the difference to \(0.003\), with an interval of \([-0.74,0.60]\).

In Fig.~\ref{fig:rmechanism}c, each scheme's error curve is calculated using Eq.~\eqref{eq:rupdate}. When \(B>0\), the fraction that minimizes error on \([0,1]\) is \(\min\{1,\max\{0,A/B\}\}\). This point describes where the error of an individual scheme is lowest. The fraction at which the gains of the two schemes are equal is determined by Eq.~\eqref{eq:rc}.

\subsection{Gain from the late reading, training thresholds, and target accuracy}\label{sec:sresource}

\sublead{Gain estimates from the same pulse readings.}
For KIT, with \(12\) cells used to train the least-squares model, the short and long tests yielded held-out mean squared errors of \(0.6936\) and \(0.7521\,\sq\) without the early reading. With the \(10\ms\) reading, the corresponding errors were \(0.2563\) and \(0.2306\,\sq\). The contrast computed from the four unrounded errors gives \(P_{12}(1)=0.0843\,\sq\). For Fig.~\ref{fig:overview}b, we estimated the two terms over the full historical dataset as described in Supplementary Material~\ref{sec:sestimate}. Information overlap was \(0.0095\,\sq\), and the saving in learning cost was \(0.0932\,\sq\), giving a net gain of \(0.0837\,\sq\). The historical estimates in Figs.~\ref{fig:rboundary} and \ref{fig:rmodels} use only conditions outside the current training set and therefore differ slightly from those in Fig.~\ref{fig:overview}b.

\sublead{Training size at which continued measurement begins to yield positive gain.}
Under full correction, the strict inequality in Eq.~\eqref{eq:rsize} gives thresholds of \(14\) cells without the early reading and \(9\) with it. Estimating learning cost from the full historical dataset gives thresholds of \(21\) and \(10\) cells. Estimating gain on historical conditions excluded from the current training set gives \(22\) and \(10\) cells, matching the held-out results. Over the tested range of \(8\) to \(40\) cells, the empirical threshold is the smallest training size for which the gain is positive at that and all larger sizes tested.

\sublead{Sample size required to reach target accuracy.}
Figure~\ref{fig:rtime}c,d compares the training set sizes required to reach \(0.50\,\mo\) at a fixed test duration and number of readings. Table~\ref{tab:sntrain} gives the threshold for each split. The first sample size criterion compares the error before and after extending the test. The second compares the model's error with an external accuracy target.

\end{document}